\documentclass[10pt,letterpaper]{article}

\usepackage[left=0.72in,right=0.72in,top=0.72in,bottom=0.72in]{geometry}
\usepackage{amsmath,amssymb,amsthm,mathtools}

\usepackage[T1]{fontenc}
\usepackage{lmodern}
\usepackage{microtype}
\usepackage{needspace}
\usepackage{bm}
\usepackage{booktabs,tabularx,array}
\usepackage{xcolor}
\usepackage[most]{tcolorbox}
\usepackage{titlesec}
\usepackage{fancyhdr}
\usepackage{tocloft}
\usepackage[numbers,sort&compress]{natbib}
\usepackage[unicode]{hyperref}
\usepackage{bookmark}
\providecommand{\doi}[1]{\href{https://doi.org/#1}{doi:\nolinkurl{#1}}}
\hypersetup{
  pdftitle={The One Half Threshold for Local Additivity of Renyi Output Entropy},
  pdfauthor={Sirui Yang and Gilad Gour},
  bookmarksnumbered=true,
  bookmarksdepth=1,
  colorlinks=false,
  pdfborder={0 0 1},
  linkbordercolor={1 0 0},
  citebordercolor={0 1 0},
  urlbordercolor={0 1 1},
  linktoc=all
}
\renewcommand{\thesection}{\Roman{section}}
\renewcommand{\thesubsection}{\thesection.\Alph{subsection}}
\renewcommand{\thesubsubsection}{\arabic{subsubsection}}

\titleformat{\section}[block]
  {\centering\bfseries}{\thesection.}{0.8em}{}
\titleformat{\subsection}[block]
  {\centering\bfseries}{\thesubsection.}{0.8em}{}
\titleformat{\subsubsection}[block]
  {\bfseries}{\thesubsubsection.}{0.6em}{}
\titlespacing*{\section}{0pt}{18pt}{12pt}
\titlespacing*{\subsection}{0pt}{14pt}{10pt}
\titlespacing*{\subsubsection}{0pt}{10pt}{6pt}
\titleformat{\paragraph}[block]{\bfseries}{}{0pt}{}
\titlespacing*{\paragraph}{0pt}{9pt}{5pt}

\fancypagestyle{plain}{%
  \fancyhf{}
  \fancyhead[R]{\small\thepage}
}

\newtheoremstyle{paperstyle}%
  {4pt}{4pt}{\normalfont}{}
  {\bfseries}{.}{0.5em}{}
\theoremstyle{paperstyle}
\newtheorem{theorem}{Theorem}
\newtheorem{lemma}[theorem]{Lemma}
\newtheorem{proposition}[theorem]{Proposition}
\newtheorem{corollary}[theorem]{Corollary}
\newtheorem{definition}[theorem]{Definition}

\tcbset{paperstatement/.style={
  enhanced,breakable,lines before break=5,boxrule=0.8pt,arc=3pt,
  left=8pt,right=8pt,top=6pt,bottom=6pt,
  before skip=9pt,after skip=9pt
}}
\definecolor{theoremframe}{RGB}{25,45,210}
\definecolor{theoremback}{RGB}{246,246,255}
\definecolor{lemmaframe}{RGB}{0,175,20}
\definecolor{lemmaback}{RGB}{244,255,244}
\definecolor{definitionframe}{RGB}{112,0,112}
\definecolor{definitionback}{RGB}{252,246,252}

\tcolorboxenvironment{theorem}{
  paperstatement,colback=theoremback,colframe=theoremframe
}
\tcolorboxenvironment{lemma}{
  paperstatement,colback=lemmaback,colframe=lemmaframe
}
\tcolorboxenvironment{corollary}{
  paperstatement,colback=lemmaback,colframe=lemmaframe
}
\tcolorboxenvironment{definition}{
  paperstatement,colback=definitionback,colframe=definitionframe
}
\tcolorboxenvironment{proposition}{
  paperstatement,colback=theoremback,colframe=theoremframe
}

\DeclareMathOperator{\Tr}{Tr}
\DeclareMathOperator{\diag}{diag}
\DeclareMathOperator{\rank}{rank}
\newcommand{\C}{\mathbb C}
\newcommand{\R}{\mathbb R}
\newcommand{\norm}[1]{\lVert #1\rVert}
\newcommand{\ip}[2]{\langle#1,#2\rangle}
\allowdisplaybreaks[1]
\begin{document}

\pagestyle{empty}
\thispagestyle{empty}
\begin{center}
{\large\bfseries The One Half Threshold for Local Additivity of R\'enyi Output Entropy\par}
\vspace{1.4em}
{Sirui Yang$^{1}$ and Gilad Gour$^{1,2}$\par}
\vspace{0.35em}
{\itshape $^{1}$Mathematics with Computer Science Program, Guangdong Technion--Israel\par
Institute of Technology, Shantou, Guangdong 515063, China\par}
{\itshape $^{2}$Faculty of Mathematics, Helen Diller Quantum Center,\par
Technion--Israel Institute of Technology, Haifa 3200003, Israel\par}
\end{center}

\vspace{0.8em}
\noindent
\noindent
Recent counterexamples show that the minimum output R\'enyi entropy is
globally nonadditive at every positive order. But how much entanglement
does it take to lower the output entropy near a product of locally
minimizing inputs? We show that the answer changes sharply at
\(\alpha=\tfrac{1}{2}\). For \(0<\alpha<\tfrac{1}{2}\), arbitrarily weak
entanglement can lower the entropy even when both factor minima are full
rank and nondegenerate. For \(\tfrac{1}{2}<\alpha<1\), products of
full-rank local minima remain local minima even when both are degenerate,
and local quadratic growth is preserved under tensor products at any
rank. At \(\alpha=\tfrac{1}{2}\) itself, rank makes the difference.
Full-rank minima remain locally stable, but a rank-deficient minimum
with quadratic growth can lose even local minimality when tensored
with itself.

\vspace{1.3em}
\begingroup
\small
\tableofcontents
\thispagestyle{empty}
\endgroup
\clearpage
\pagestyle{fancy}

\section{Introduction}\label{sec:introduction}

How little entropy can a quantum channel produce? The answer depends
on what we feed into it. A channel can turn a pure input into a mixed
output, and some inputs retain more purity than others. The minimum
output entropy tells us how well the channel can do with the best
choice of input. For a finite-dimensional channel $\mathcal N$, we
write $H_\alpha^{\min}(\mathcal N)$ for the minimum output R\'enyi
entropy over pure inputs, with $H_1$ denoting the von Neumann entropy.
There is also an entanglement interpretation. In a Stinespring
representation, this quantity is the least R\'enyi entanglement
between the output and the environment among unit vectors in the
image of the Stinespring
isometry~\cite{AmosovHolevoWerner2000,KingRuskai2001}.

Now consider two channels used in parallel. On a product input,
their outputs are also in product form, and their entropies add.
Thus the least entropy attainable with product inputs is
$H_\alpha^{\min}(\mathcal N_1)+H_\alpha^{\min}(\mathcal N_2)$.
Global additivity asks whether this value is still optimal when
the inputs may be entangled, that is, whether
\[
  H_\alpha^{\min}(\mathcal N_1\otimes\mathcal N_2)
  =
  H_\alpha^{\min}(\mathcal N_1)+H_\alpha^{\min}(\mathcal N_2).
\]
For every positive R\'enyi order, there are channel pairs for which
an entangled input gives a strictly lower
value~\cite{HaydenWinter2008,Hastings2009,LeungLovitzWu2026,ZhenZhuChenWang2026}.

A global violation leaves open what happens near a product of
minimizing inputs. Suppose each input is a local minimum for its
own channel. Small independent changes to the two inputs cannot
lower the joint output entropy. Can an arbitrarily small
perturbation that entangles them do so? We call the preservation
of local minimality under joint perturbations \emph{local additivity}.
A product of local minima can remain locally optimal even if an
input farther away gives a lower entropy. When both factors are
global minimizers, global additivity makes their product a global
minimum. In that case, a failure of local additivity would show that
inputs with arbitrarily little entanglement already beat the sum
of the separate minima. For $\alpha\geq 1$, earlier work gave a positive answer to the local
additivity question under nondegeneracy assumptions, both for the von
Neumann entropy ($\alpha=1$)~\cite{GourFriedland2013,RuskaiYard2023}
and for the R\'enyi entropies of order $\alpha>1$~\cite{GourKemp2017}.
Here we study what happens for $0<\alpha<1$.

When the minimizing
matrix representatives are invertible, the behavior changes at
$\alpha=1/2$. For every $0<\alpha<1/2$, we construct a channel
for which $|0\rangle$ is a nondegenerate local minimum with a
full-rank output. On two copies of this channel, the input
\[
  |\psi_t\rangle=\frac{|00\rangle+t|11\rangle}{\sqrt{1+t^2}}
\]
has strictly lower output entropy than $|00\rangle$ for every
sufficiently small nonzero real $t$. As $t\to0$, these inputs
approach $|00\rangle$ and their entanglement tends to zero.
For $1/2\leq\alpha<1$, we prove that the product of any two
invertible local minima remains a local minimum, even when the
factor minima are degenerate.

At singular minima, the endpoint behaves differently. For
$1/2<\alpha<1$, we show that local quadratic growth is preserved
under tensor products at arbitrary rank, including in rectangular
matrix subspaces. At $\alpha=1/2$, we construct a singular local
minimum with quadratic growth whose tensor square is no longer a
local minimum. Table~\ref{tab:local-global-orders} places these
results alongside the known results for $\alpha\geq1$.

\begin{table}[!htbp]
\centering
\caption{Global and local additivity of the minimum output R\'enyi entropy.
The local results for $0<\alpha<1$ are proved in this paper.}
\label{tab:local-global-orders}
\smallskip
\renewcommand{\arraystretch}{1.18}
\begin{tabularx}{\linewidth}{@{}p{0.14\linewidth}p{0.19\linewidth}X@{}}
\toprule
R\'enyi order & Global additivity & Local additivity \\
\midrule
$0<\alpha<1/2$ &
Can fail~\cite{LeungLovitzWu2026,ZhenZhuChenWang2026}. &
Can fail even at an invertible, nondegenerate minimum in a
two-dimensional complex subspace of $M_3(\C)$
(Theorem~\ref{thm:counter}). \\
\addlinespace[3pt]
$\boldsymbol{\alpha=1/2}$ &
Can fail~\cite{LeungLovitzWu2026,ZhenZhuChenWang2026}. &
Holds at invertible minima (Theorem~\ref{thm:positive}).
Can fail at a singular minimum with quadratic growth
(Theorem~\ref{end:thm:main}). \\
\addlinespace[3pt]
$1/2<\alpha<1$ &
Can fail~\cite{LeungLovitzWu2026,ZhenZhuChenWang2026}. &
Holds at invertible minima (Theorem~\ref{thm:positive}).
Quadratic growth is preserved at any rank, including in rectangular
matrix subspaces (Theorem~\ref{ext:thm:singular}). \\
\midrule
$\alpha=1$ &
Can fail~\cite{Hastings2009}. &
Holds if at least one factor minimum is
nondegenerate~\cite{GourFriedland2013,RuskaiYard2023}. \\
\addlinespace[3pt]
$\alpha>1$ &
Can fail~\cite{HaydenWinter2008}. &
Holds if at least one factor minimum is
nondegenerate~\cite{GourKemp2017}. \\
\bottomrule
\end{tabularx}
\par\smallskip
\begin{minipage}{\linewidth}\small
At a smooth minimum, nondegeneracy means that the projective Hessian
is positive definite. Local quadratic growth means that, near the
minimum, the objective increases by at least a positive constant
times the squared distance to the minimum, modulo phase.
\end{minipage}
\end{table}

\paragraph{Why one half appears.}
Write $X$ for the coefficient matrix of a unit vector in the
Stinespring image. The channel output is $XX^*$, whose eigenvalues
are the squares of the singular values $\sigma_j(X)$. For
$0<\alpha<1$, minimizing the output R\'enyi entropy is therefore
equivalent to minimizing
\[
  \operatorname{Tr}\bigl[(XX^*)^\alpha\bigr]
  = \sum_j \sigma_j(X)^{2\alpha}
\]
on the unit sphere of the corresponding matrix subspace. Taking
the tensor product of two channels amounts to taking the tensor
product of their matrix subspaces. At $\alpha=1/2$, the exponent
$2\alpha$ reaches one and the objective becomes the trace norm.

At invertible representatives, the threshold appears in the
second variation. Below one half, our two-dimensional subspace
of $M_3(\C)$ has a minimum with a positive definite projective
Hessian, yet its tensor square has an entangling direction of
negative curvature. For $1/2\leq\alpha<1$, the second variation
is strictly positive in directions that are orthogonal to the
first-order variations of the individual factors. A separate
nonlinear estimate controls the flat directions inherited from
the factors, so the argument also applies to degenerate minima.

At a singular representative, a perturbation can also create
singular values that were initially zero. If a new singular value
is of order $t^2$, it contributes at order $|t|^{4\alpha}$ to the
objective. For $1/2<\alpha<1$, this is higher than quadratic order.
At $\alpha=1/2$, the contribution is itself quadratic and can
offset negative curvature in a single factor. Our endpoint
example uses this mechanism to obtain quadratic growth at a
singular minimum whose tensor square can be perturbed to lower
the entropy.

\paragraph{Related work.}
At $\alpha=1$, the additivity conjecture for minimum output entropy
is equivalent to the corresponding conjectures for Holevo capacity
and entanglement of formation~\cite{Shor2004}.
Channel--state correspondences~\cite{MatsumotoShimonoWinter2004}
and strong-superadditivity formulations
\cite{AudenaertBraunstein2004,Pomeransky2003} relate these
problems. Complementary-channel duality
\cite{Holevo2007,KingMatsumotoNathansonRuskai2007} and reductions to
unital channels and to pairs of identical channels
\cite{Fukuda2007,FukudaWolf2007} simplify the global problem.

Several classes of channels satisfy global additivity with an
arbitrary partner in the regimes covered by the corresponding
results. These include entanglement-breaking channels
\cite{Shor2002,King2003}, unital qubit channels
\cite{KingUnital2002}, depolarizing channels
\cite{KingDepolarizing2003}, and diagonal channels
\cite{KingDiagonal2006}. For general qubit channels, known results
cover $\alpha=2$ and $\alpha\geq4$~\cite{KingKoldan2006}, with
additional criteria at order two~\cite{KingRuskai2004}. Additivity
also holds for transpose-depolarizing channels at
$\alpha=1$~\cite{DattaHolevoSuhov2006} and for finite products of
Werner--Holevo channels at $1\leq\alpha\leq2$
\cite{AlickiFannes2004}.

Werner and Holevo gave the first counterexample to multiplicativity
of the maximal output $p$-norm~\cite{WernerHolevo2002}. Subsequent
work established violations of global additivity at every
$\alpha>1$~\cite{HaydenWinter2008}, at $\alpha=1$~\cite{Hastings2009},
and at orders near zero~\cite{CubittEtAl2008}. Recent constructions
complete the picture for positive orders
\cite{LeungLovitzWu2026,ZhenZhuChenWang2026}. The counterexample
literature also includes refined proofs and dimension bounds
\cite{FukudaKingMoser2010,BrandaoHorodecki2010,FukudaKing2010},
as well as geometric and random-matrix approaches
\cite{AubrunSzarekWerner2010,AubrunSzarekWerner2011,CollinsNechita2011,Fukuda2014}.
Further examples exhibit gaps approaching one bit
\cite{BelinschiCollinsNechita2016} and violations by PPT channels
at large orders~\cite{FukudaNechita2015}. Constructive violations
are known for all $\alpha>2$~\cite{GrudkaHorodeckiPankowski2010}
and all $\alpha>1$~\cite{DerksenLovitz2026}.

The local problem has a separate history. Local tensorization was
established under local commutativity at $\alpha=1$ and with a
two-dimensional factor at $\alpha=2$~\cite{FGR2011}. At $\alpha=1$,
local additivity was subsequently proved under a nondegeneracy
assumption~\cite{GourFriedland2013}. A later treatment simplified
the proof and extended it to the maximization of relative entropy
with respect to a fixed reference state~\cite{RuskaiYard2023}.
For $\alpha>1$, it suffices that at least one factor minimum is
nondegenerate~\cite{GourKemp2017}. These results left open the
range $0<\alpha<1$. Our results settle this range for invertible
representatives. For $1/2<\alpha<1$, it remains open whether
singular local minima without quadratic growth remain local
minima under tensor products.

Section~\ref{sec:preliminaries} develops the variational framework,
and Section~\ref{sec:counter} constructs the counterexample below
one half. Section~\ref{sec:positive-regime} proves the positive
results, and Section~\ref{sec:singular-endpoint} treats the singular
endpoint. Section~\ref{sec:discussion} discusses open questions.
The appendices give the auxiliary constructions and block identities.

\section{Variational formulas}\label{sec:preliminaries}

\subsection{Projective matrix formulation}\label{subsec:projective}
Write $M_{m,n}(\C)$ for the complex $m\times n$ matrices and
$M_n(\C)=M_{n,n}(\C)$. We use $X^*$ for the conjugate transpose,
$X^T$ for the transpose, and $\Tr$ for the unnormalized trace.
The singular values $\sigma_j(X)$ are listed in nonincreasing order.
For $1\le p\le\infty$, define the matrix $p$-norm by
\[
\|X\|_p= 
\begin{cases}
\left(\sum_j\sigma_j(X)^p\right)^{1/p}, & 1\le p<\infty,\\
\max_j\sigma_j(X), & p=\infty.
\end{cases}
\]
Thus $\|X\|_1=\sum_j\sigma_j(X)$ and
$\|X\|_2=(\Tr(X^*X))^{1/2}$. For every $p>0$, set
\[
 f_p(X)=\sum_j\sigma_j(X)^p=\Tr[(XX^*)^{p/2}].
\]
All matrix subspaces and spans are over $\C$, with inner product
$\ip{X}{Y}= \Tr(X^*Y)$. For vectors, $\|\cdot\|_2$ also denotes
the Euclidean norm. Write
$S(K)= \{X\in K:\|X\|_2=1\}$ for the unit sphere of a
matrix subspace $K$.

Let $\mathcal N:M_d(\C)\to M_m(\C)$ have a Stinespring isometry
$V:\C^d\to\C^m\otimes\C^n$. Represent $V|\psi\rangle$ by its coefficient matrix
$X=(x_{jk})$:
\[
 V|\psi\rangle=\sum_{j=1}^m\sum_{k=1}^n x_{jk}|j\rangle\otimes|k\rangle,
 \qquad X\in M_{m,n}(\C).
\]
The coefficient correspondence is an isometric isomorphism between
$M_{m,n}(\C)$ and $\C^m\otimes\C^n$.
Let $K$ be the matrix subspace corresponding to $\operatorname{ran}V$.
Then $X\in K$ and $\|X\|_2=\|\psi\|_2$, so unit inputs correspond to matrices
in $S(K)$. The channel output is
\begin{equation}\label{eq:channel-matrix}
\mathcal N(|\psi\rangle\langle\psi|)=XX^*.
\end{equation}
Conversely, any nonzero matrix subspace $K$ defines a channel: choose an
isometry from $\C^{\dim_{\C}K}$ onto the corresponding vector subspace and
trace out the second factor.

For the entropy problem, fix $0<\alpha<1$ and write $p=2\alpha\in(0,2)$.
The output R\'enyi entropy can therefore be expressed as
\begin{equation}\label{eq:defH}
H_\alpha(XX^*)
= \frac{\log\sum_j\sigma_j(X)^{2\alpha}}{1-\alpha}
=\frac{\log f_p(X)}{1-\alpha}.
\end{equation}
Since $0<\alpha<1$, the function
$t\mapsto (1-\alpha)^{-1}\log t$ has a strictly positive
derivative on $(0,\infty)$. Therefore, $H_\alpha(XX^*)$
and $f_p(X)$ have the same local minima and strict
local minima, and local quadratic growth of one is
equivalent to that of the other.

Multiplying $X$ by a global phase leaves the output $XX^*$ unchanged,
so we work on the unit sphere modulo phase.
At the class of $X\in S(K)$, the projective tangent space is represented by
\begin{equation}\label{eq:tangentV}
 V_X= K\cap X^\perp
 =\{H\in K:\Tr(X^*H)=0\}.
\end{equation}
For small $H\in V_X$, a nearby projective point is represented by
\[
 \frac{X+H}{\sqrt{1+\|H\|_2^2}}.
\]
Here $H$ includes the perturbation size and need not have unit norm.
At a smooth point of $f_p$, define the second variation along
$H\in V_X$ by
\begin{equation}\label{eq:def-second-variation}
 D_H^2f_p(X)= 
 \left.\frac{d^2}{dt^2}
 f_p\!\left(\frac{X+tH}{\sqrt{1+t^2\|H\|_2^2}}\right)
 \right|_{t=0}.
\end{equation}
At a critical point this is the quadratic form of the real projective
Hessian.
A local minimum is nondegenerate if that Hessian is positive
definite. 

After regrouping the output and environment factors, the channel
$\mathcal N_1\otimes\mathcal N_2$ corresponds to $K_1\otimes K_2$.
The product input corresponds to $X_1\otimes X_2$, and
\[
 f_p(X_1\otimes X_2)=f_p(X_1)f_p(X_2).
\]

\begin{definition}[Local additivity]\label{def:local-additivity}
Let $X_i\in S(K_i)$ be local minima of $f_p$, for $i=1,2$.
Local additivity holds at $(X_1,X_2)$ if $X_1\otimes X_2$ is a local
minimum on $S(K_1\otimes K_2)$.
\end{definition}

\subsection{Second variation at an invertible point}
Let $p=2\alpha\in(0,2)$ and $X=\diag(s_1,\ldots,s_n)>0$.
For $s,u>0$, define the divided differences below, using continuous
extensions when $s=u$:
\begin{align}
 m_p(s,u)&= \frac{s^{p-1}-u^{p-1}}{s-u},&
 a_p(s,u)&= \frac{s^{p-1}+u^{p-1}}{s+u},\label{eq:mp}\\
 g_p(s,u)&= \frac{m_p(s,u)+a_p(s,u)}2
 =\frac{s^p-u^p}{s^2-u^2},&
 e_p(s,u)&= \frac{a_p(s,u)-m_p(s,u)}2
 =\frac{s u^{p-1}-u s^{p-1}}{s^2-u^2}.\label{eq:ge}
\end{align}
In particular,
\begin{equation}\label{eq:coincident}
 m_p(s,s)=(p-1)s^{p-2},\quad a_p(s,s)=s^{p-2},\quad
 g_p(s,s)=\frac p2s^{p-2},\quad e_p(s,s)=\frac{2-p}{2}s^{p-2}.
\end{equation}
For $Y=(y_{ij})\in M_n(\C)$, define
\begin{equation}\label{eq:AxCx}
 A_X(Y)= \sum_{i,j}g_p(s_i,s_j)|y_{ij}|^2,\qquad
 C_X(Y)= \sum_{i,j}e_p(s_i,s_j)y_{ij}y_{ji}.
\end{equation}
The coefficients $m_p,a_p$ separate Hermitian and anti-Hermitian curvature;
the positive coefficients $g_p,e_p$ separate its phase-invariant and phase-dependent parts.
The sign change of $m_p(s,s)$ at $p=1$ explains the invertible threshold.

\begin{lemma}[Second variation at an invertible point]\label{lem:hessian}
Let $X= \diag(s_1,\dots,s_n)>0$. For $Y\in M_n(\C)$, define
$W= (Y+Y^*)/2$ and $Z= (Y-Y^*)/(2i)$. Then
\begin{equation}\label{eq:unnormalized-hessian}
 \frac1p
 \left.\frac{d^2}{d\tau^2}f_p(X+\tau Y)\right|_{\tau=0}
 =\sum_{i,j}m_p(s_i,s_j)|w_{ij}|^2
  +\sum_{i,j}a_p(s_i,s_j)|z_{ij}|^2.
\end{equation}
Equivalently,
\begin{equation}\label{eq:AxCx-identity}
 \frac1p
 \left.\frac{d^2}{d\tau^2}f_p(X+\tau Y)\right|_{\tau=0}
 =A_X(Y)-\operatorname{Re} C_X(Y).
\end{equation}
Consequently, if $\|X\|_2=1$ and $Y\perp X$,
\begin{equation}\label{eq:hessian}
 \frac1p
 \left.\frac{d^2}{d\tau^2}
 f_p\!\left(
 \frac{X+\tau Y}{\sqrt{1+\tau^2\norm{Y}_2^2}}
 \right)\right|_{\tau=0}
 =A_X(Y)-\operatorname{Re} C_X(Y)-f_p(X)\norm{Y}_2^2.
\end{equation}
\end{lemma}

\begin{proof}
We compute the unnormalized second variation by Hermitian dilation,
then account for the unit-sphere normalization.
Set $p= 2\alpha$. For $T\in M_n(\C)$, define
\[
\widehat T= 
\begin{pmatrix}0&T\\T^*&0\end{pmatrix},
\qquad f(r)= |r|^p\quad(r\in\R).
\]
The eigenvalues of $\widehat T$ are the signed singular
values of $T$, so $\Tr f(\widehat T)=2f_p(T)$.
The spectrum of $\widehat X$ is separated from zero,
where $f$ may fail to be smooth.

We use the following spectral-trace identity~\cite{GourKemp2017}.
For a diagonal Hermitian matrix
$D=\diag(\lambda_1,\ldots,\lambda_{2n})$
and a Hermitian perturbation $Y_0=(y^{(0)}_{ab})$,
with $f$ twice continuously differentiable near the spectrum of $D$,
\begin{equation}\label{eq:spectral-trace-second}
\left.\frac{d^2}{d\tau^2}\Tr f(D+\tau Y_0)\right|_{\tau=0}
=\sum_{a,b=1}^{2n}
\frac{f'(\lambda_a)-f'(\lambda_b)}
{\lambda_a-\lambda_b}|y^{(0)}_{ab}|^2.
\end{equation}
Coincident eigenvalues use the continuous extension $f''(\lambda_a)$.

Define
\[
U= \frac1{\sqrt2}
\begin{pmatrix}I_n&I_n\\I_n&-I_n\end{pmatrix}.
\]
Direct multiplication gives
\[
U^*\widehat XU=\diag(X,-X),\qquad
U^*\widehat YU=
\begin{pmatrix}W&-iZ\\iZ&-W\end{pmatrix}.
\]
Since $f'(r)=p\,\operatorname{sgn}(r)|r|^{p-1}$
for $r\ne0$, we have
\[
\frac{f'(s_i)-f'(s_j)}{s_i-s_j}
=pm_p(s_i,s_j),
\qquad
\frac{f'(s_i)-f'(-s_j)}{s_i+s_j}
=pa_p(s_i,s_j).
\]
Thus the same-sign eigenvalue pairs contribute the terms
involving $W$, while opposite-sign pairs contribute those
involving $Z$. Each contribution occurs twice.
Since $\Tr f(\widehat T)=2f_p(T)$,
equation~\eqref{eq:spectral-trace-second} gives
\eqref{eq:unnormalized-hessian}.

Next, since $W=W^*$ and $Z=Z^*$,
\[
\operatorname{Re}(y_{ij}y_{ji})
=|w_{ij}|^2-|z_{ij}|^2.
\]
By the symmetry of $g_p$, we also have
\[
A_X(Y)=\sum_{i,j}g_p(s_i,s_j)
\bigl(|w_{ij}|^2+|z_{ij}|^2\bigr).
\]
Consequently, using $g_p-e_p=m_p$ and $g_p+e_p=a_p$,
\[
A_X(Y)-\operatorname{Re}C_X(Y)
=\sum_{i,j}m_p(s_i,s_j)|w_{ij}|^2
+\sum_{i,j}a_p(s_i,s_j)|z_{ij}|^2,
\]
which proves~\eqref{eq:AxCx-identity}.

Finally, by the homogeneity of $f_p$,
\[
f_p\!\left(
\frac{X+\tau Y}{\sqrt{1+\tau^2\|Y\|_2^2}}
\right)
=(1+\tau^2\|Y\|_2^2)^{-p/2}
f_p(X+\tau Y).
\]
Differentiating twice at $\tau=0$ gives
\[
D_Y^2f_p(X)
=\left.\frac{d^2}{d\tau^2}
f_p(X+\tau Y)\right|_{\tau=0}
-p f_p(X)\|Y\|_2^2.
\]
Together with~\eqref{eq:AxCx-identity},
this proves~\eqref{eq:hessian}.
\end{proof}

\begin{proposition}[Criticality and the phase criterion]\label{prop:critical-phase}
Let $K\subset M_n(\C)$ contain a normalized matrix
$X=\diag(s_1,\dots,s_n)>0$, and let $V_X= K\cap X^\perp$.

The point $X$ is critical on the projective unit sphere if and only if
\begin{equation}\label{eq:critical}
 \Tr(X^{p-1}Y)=0
 \qquad\forall Y\in V_X.
\end{equation}
If $X$ is critical, then it is a nondegenerate local minimum if and only if
\begin{equation}\label{eq:phase}
 A_X(Y)-|C_X(Y)|
 >f_p(X)\norm{Y}_2^2
 \qquad\forall 0\neq Y\in V_X.
\end{equation}
\end{proposition}

\begin{proof}
The differential is $df_p(X)[Y]=p\operatorname{Re}\Tr(X^{p-1}Y)$. Testing $Y$ and $iY$ gives~\eqref{eq:critical}.

For $\theta\in\R$, replacing $Y$ by $e^{i\theta}Y$ leaves $A_X(Y)$ unchanged and
multiplies $C_X(Y)$ by $e^{2i\theta}$.
Minimizing~\eqref{eq:hessian} over $\theta$ gives~\eqref{eq:phase};
Taylor's theorem gives local minimality from positive definiteness.
\end{proof}

\section{Below the threshold: \texorpdfstring{$0<\alpha<1/2$}{0 < alpha < 1/2}}\label{sec:counter}

\subsection{A two-dimensional counterexample}
We balance Hermitian and anti-Hermitian perturbations so that their phase-dependent curvature cancels in one factor. In the tensor square, a negative Hermitian coefficient dominates. The one-dimensional complex tangent space makes this balance explicit: the phase criterion reduces factor positivity to one inequality.

\begin{theorem}[Local nonadditivity below one half]\label{thm:counter}
Fix $0<\alpha<1/2$ and set $p=2\alpha$. There exist a two-dimensional complex subspace $K\subset M_3(\C)$ and a normalized invertible matrix $X\in K$ such that $X$ is a nondegenerate local minimum of $f_p$ on the projective unit sphere of $K$, whereas $X\otimes X$ is not a local minimum of $f_p$ on
$S(K\otimes K)$.
\end{theorem}

\begin{proof}
Fix $p= 2\alpha\in(0,1)$ and let $t\in(0,1)$ be sufficiently small. Set
\begin{equation}
X_0= \operatorname{diag}(t,t,1),\qquad
N= 1+2t^2,\qquad X= \frac{X_0}{\sqrt N}.
\end{equation}
Using the standard matrix units, define
\begin{equation}
S= \frac{E_{12}+E_{21}}{\sqrt2},\qquad
T= \frac{E_{23}-E_{32}}{\sqrt2}.
\end{equation}
Then $S,T$ are orthonormal, with $S$ Hermitian and $T$ anti-Hermitian. Choose
\begin{equation}
r= \frac{e_p(1,t)}{e_p(t,t)}
=\frac{2t(1-t^{2-p})}{(2-p)(1-t^2)},
\qquad
Y= \frac{\sqrt r\,S+T}{\sqrt{1+r}},
\qquad
K= \operatorname{span}\{X,Y\}.
\end{equation}
Since $r>0$, the matrices $X,Y$ are orthonormal, so $V_X=\C Y$. The zero diagonal of $Y$ gives criticality by~\eqref{eq:critical}. The choice of $r$ ensures
\begin{equation}
C_{X_0}(Y)=\frac{r e_p(t,t)-e_p(1,t)}{1+r}=0,
\qquad
A_{X_0}(Y)=\frac{r g_p(t,t)+g_p(1,t)}{1+r}.
\end{equation}
Writing $q= f_p(X_0)=1+2t^p$, homogeneity gives, for every $\theta\in\mathbb R$,
\begin{equation}
\frac{D^2_{e^{i\theta}Y}f_p(X)}{p}
=\frac{N A_{X_0}(Y)-q}{N^{p/2}}.
\end{equation}
As $t\downarrow0$,
\begin{equation}
r\sim\frac{2t}{2-p},\qquad
A_{X_0}(Y)\sim\frac{p}{2-p}t^{p-1}\longrightarrow+\infty,
\qquad N,q\longrightarrow1.
\end{equation}
Thus the factor Hessian is positive definite for sufficiently small $t$. By Proposition~\ref{prop:critical-phase}, $X$ is a nondegenerate local minimum.

Now consider the unit tangent direction $Z= Y\otimes Y$ at $X\otimes X$. Its zero diagonal makes the first variation vanish. Although $S,T$ share an index, their matrix-entry supports are disjoint, so the four components $S\otimes S$, $S\otimes T$, $T\otimes S$, and $T\otimes T$ also have disjoint supports. The first and last are Hermitian, while the mixed terms are anti-Hermitian. Lemma~\ref{lem:hessian} therefore gives
\begin{equation}
\begin{aligned}
L
&=\frac1p\left.\frac{d^2}{d\tau^2}
f_p(X_0\otimes X_0+\tau Z)\right|_{\tau=0}\\
&=\frac{
r^2m_p(t^2,t^2)+2r\,a_p(t,t^2)
+\frac12\bigl[m_p(1,t^2)+m_p(t,t)\bigr]
}{(1+r)^2}.
\end{aligned}
\end{equation}
Since $X\otimes X=(X_0\otimes X_0)/N$, normalization yields
\begin{equation}
\frac{D^2_Z f_p(X\otimes X)}{p}
=\frac{N^2L-q^2}{N^p}.
\end{equation}
Set $\beta= p-1\in(-1,0)$. Every term in the numerator of the expression for $L$, except
\[
\frac12m_p(t,t)=\frac{\beta}{2}t^{\beta-1},
\]
is $O(t^{2\beta})$. Since $2\beta>\beta-1$,
\begin{equation}
L\sim\frac{\beta}{2}t^{\beta-1}
=\frac{p-1}{2}t^{p-2}\longrightarrow-\infty.
\end{equation}
As $N,q\to1$, the normalized second variation is negative for sufficiently small $t$. Choosing such a $t$ with positive factor Hessian, we conclude that $X\otimes X$ is not a local minimum.

For the channel with input basis $|0\rangle,|1\rangle$ represented by
$X,Y$, respectively, the entangled inputs
\[
|\psi_\tau\rangle
= \frac{|00\rangle+\tau|11\rangle}{\sqrt{1+\tau^2}}
\]
have smaller output entropy than $|00\rangle$ for every sufficiently small nonzero real $\tau$, by the negative second variation above.
\end{proof}

\begin{proposition}[Optimal square-matrix size]\label{prop:counter-size}
The matrix size $3$ in Theorem~\ref{thm:counter} is optimal among square-matrix counterexamples with invertible factor minima. In fact, for $0<p<2$, no complex subspace $K\subset M_2(\C)$ with $\dim_{\C}K\ge2$ admits an invertible local minimum of $f_p$ on its projective unit sphere.
\end{proposition}
\begin{proof}
By left and right unitary invariance, suppose such a minimum is $X=\diag(s,u)$ with $s\ge u>0$ and $s^2+u^2=1$. Put $q= f_p(X)$ and choose a nonzero $H\in K\cap X^\perp$. Local minimality and~\eqref{eq:hessian}, applied to $H$ and $iH$, imply
\[
A_X(H)\ge q\|H\|_2^2.
\]
If $s>u$, tangency and criticality give
\[
s h_{11}+u h_{22}=0,\qquad
s^{p-1}h_{11}+u^{p-1}h_{22}=0.
\]
Since $p<2$, these equations force $h_{11}=h_{22}=0$. Thus $A_X(H)=g_p(s,u)\|H\|_2^2$. Setting $t= u/s\in(0,1)$, we obtain
\[
g_p(s,u)-q
=2s^p\frac{t^2-t^p}{1-t^2}<0,
\]
a contradiction. If $s=u$, then $q=s^{p-2}$ and $g_p(s,s)=(p/2)q<q$, again contradicting $A_X(H)\ge q\|H\|_2^2$. Square matrices of size $1$ admit no two-dimensional subspace, completing the claim.
\end{proof}

\section{At and above the threshold: \texorpdfstring{$1/2\le\alpha<1$}{1/2 <= alpha < 1}}\label{sec:positive-regime}
We first treat invertible minima, allowing degenerate factor Hessians, and then examine rank-deficient matrices. Subsection~\ref{subsec:projective} translates the matrix results into local output-entropy statements for pure inputs.

\subsection{Invertible local minima}\label{sec:positive}
Fix $p= 2\alpha\in[1,2)$ and normalized invertible local minima
$X_i\in K_i\subset M_{n_i}(\C)$ for $i=1,2$. Write
$V_i= K_i\cap X_i^\perp$ and $q_i= f_p(X_i)$.
For a normalized invertible $X$, define
$b_X(H)= p^{-1}D_H^2f_p(X)$ for $H\in V_X$.
In the positive diagonal coordinates of Lemma~\ref{lem:hessian}, this is
\[
 b_X(H)=A_X(H)-\operatorname{Re} C_X(H)-f_p(X)\|H\|_2^2.
\]
By Lemma~\ref{lem:hessian} and the phase criterion, local minimality implies criticality and
\[
 A_{X_i}(Y)-|C_{X_i}(Y)|\ge q_i\|Y\|_2^2,
 \qquad Y\in V_i.
\]
The inequality need not be strict: local minima may have zero Hessian directions.

Since \(K_i=\C X_i\oplus V_i\), we have the orthogonal decomposition
\begin{equation}\label{eq:tangentdecomp}
\begin{aligned}
V_{X_1\otimes X_2}
&=(K_1\otimes K_2)\cap(X_1\otimes X_2)^\perp\\
&=(V_1\otimes\C X_2)
\oplus(\C X_1\otimes V_2)
\oplus(V_1\otimes V_2).
\end{aligned}
\end{equation}
The first two summands vary one factor each; the third varies both. Factor criticality and~\eqref{eq:critical} imply that $X_1\otimes X_2$ is critical. We prove that the Hessian is positive definite on the third summand, then use a nonlinear estimate to handle factor directions with zero second variation.

\Needspace{8\baselineskip}
\subsubsection*{Scalar comparison for tensor curvature}

\begin{lemma}\label{lem:scalar}
Let $s,u,t,v>0$ and $1/2\le\alpha<1$, with $p=2\alpha$. The coefficients in~\eqref{eq:mp}--\eqref{eq:ge} satisfy
\begin{align}
 m_p(st,uv)&\ge g_p(s,u)g_p(t,v)-e_p(s,u)e_p(t,v),\label{eq:scalar-m}\\
 a_p(st,uv)&> g_p(s,u)g_p(t,v)+e_p(s,u)e_p(t,v).\label{eq:scalar-p}
\end{align}
\end{lemma}

\begin{proof}
Put $\beta= p-1\in[0,1)$ and write
\[
s=ae^\xi,\quad u=ae^{-\xi},\qquad
t=be^\eta,\quad v=be^{-\eta},
\]
where $a,b>0$ and $\xi,\eta\in\R$. Define
\[
M(x)=\frac{\sinh(\beta x)}{\sinh x},
\qquad
P(x)=\frac{\cosh(\beta x)}{\cosh x},
\]
with $M(0)=\beta$ and $P(0)=1$. Then
\[
\begin{aligned}
M(\xi)&=a^{2-p}m_p(s,u),
& P(\xi)&=a^{2-p}a_p(s,u),\\
M(\eta)&=b^{2-p}m_p(t,v),
& P(\eta)&=b^{2-p}a_p(t,v),\\
M(\xi+\eta)&=(ab)^{2-p}m_p(st,uv),
& P(\xi+\eta)&=(ab)^{2-p}a_p(st,uv).
\end{aligned}
\]
Using the definitions of $g_p,e_p$ and cancelling
$(ab)^{p-2}>0$, it suffices to prove
\[
M(\xi+\eta)\ge
\frac{M(\xi)P(\eta)+P(\xi)M(\eta)}2,
\qquad
P(\xi+\eta)>
\frac{P(\xi)P(\eta)+M(\xi)M(\eta)}2.
\]

For $0<\beta<1$ and $x>0$, strict concavity of
$\tanh$ gives
\[
(\log M)'(x)=\beta\coth(\beta x)-\coth x<0.
\]
Thus $M$ is nonincreasing in $|x|$, also when
$\beta=0$, for which $M\equiv0$. Moreover,
$0\le M(x)<P(x)$, since
\[
\frac{M(x)}{P(x)}
=\frac{\tanh(\beta x)}{\tanh x}<1
\quad(x\ne0),
\]
and $M(0)=\beta<1=P(0)$.

For $\xi\eta\ne0$, the addition formulas give
\begin{align*}
&M(\xi+\eta)
-\frac{M(\xi)P(\eta)+P(\xi)M(\eta)}2\\
&\quad=
\frac{\sinh^2(\xi-\eta)}
{\sinh(2\xi)\sinh(2\eta)}
\bigl[M(\xi-\eta)-M(\xi+\eta)\bigr]
\ge0.
\end{align*}
Indeed, $|\xi-\eta|\le|\xi+\eta|$ exactly when
$\xi\eta\ge0$, so the bracket and denominator
have the same weak sign. Continuity covers
$\xi\eta=0$. Similarly,
\begin{align*}
&P(\xi+\eta)
-\frac{P(\xi)P(\eta)+M(\xi)M(\eta)}2\\
&\quad=
\frac{\cosh(\xi-\eta)}{2\cosh(\xi+\eta)}
\bigl[P(\xi)P(\eta)-M(\xi)M(\eta)\bigr]
>0,
\end{align*}
since $0\le M<P$. This proves both claims.
\end{proof}

The first comparison can fail for $\beta<0$. In this range, Section~\ref{sec:counter} uses a negative $m_p$ coefficient to construct a counterexample.

\subsubsection*{From factor bounds to mixed curvature}

Separate left and right unitary transformations, applied to each $K_i$ as well as $X_i$, allow us to assume
\[
 X_i=\diag(s_1^{(i)},\ldots,s_{n_i}^{(i)})>0.
\]
Adjoints use these fixed ambient coordinates; $K_i$ need not be adjoint-closed.

Set $d_i=\dim_{\C}V_i$ and choose an orthonormal complex basis $\{E_j^{(i)}\}_{j=1}^{d_i}$ of $V_i$. Identify
$Y=\sum_{j=1}^{d_i}c_jE_j^{(i)}$ with its coefficient vector $c\in\C^{d_i}$. Define the coefficient matrices $G_i,Z_i\in M_{d_i}(\C)$ and $D_i$ by
\[
 A_{X_i}(Y)=c^*G_ic,\qquad
 C_{X_i}(Y)=c^TZ_ic,\qquad D_i= G_i-q_iI_{d_i},
\]
where $G_i$ is Hermitian and $Z_i$ is complex symmetric. The phase criterion gives
\begin{equation}\label{eq:semiphase}
 |c^TZ_ic|\le c^*D_ic,\qquad D_i\ge0.
\end{equation}
A mixed perturbation can be a sum of simple tensors, so estimates on individual tensor directions do not suffice. The next lemma transfers the factor bound to every coefficient vector, including when $D_i$ is singular.

\begin{lemma}[Semidefinite tensor contraction]\label{lem:takagi}
For $i=1,2$, suppose Hermitian matrices $D_i\in M_{d_i}(\C)$ with $D_i\ge0$ and complex symmetric matrices $Z_i\in M_{d_i}(\C)$ satisfy~\eqref{eq:semiphase}. Then
\begin{equation}\label{eq:contract}
 |c^T(Z_1\otimes Z_2)c|\le c^*(D_1\otimes D_2)c
\end{equation}
for every $c\in\C^{d_1d_2}$.
\end{lemma}
\begin{proof}
For $\varepsilon>0$, set
\[
D_{i,\varepsilon}= D_i+\varepsilon I,
\qquad
F_{i,\varepsilon}
=(D_{i,\varepsilon}^{-1/2})^T
Z_iD_{i,\varepsilon}^{-1/2}.
\]
By~\eqref{eq:semiphase} and $D_i\le D_{i,\varepsilon}$,
\[
|z^TF_{i,\varepsilon}z|
\le z^*D_{i,\varepsilon}^{-1/2}
D_iD_{i,\varepsilon}^{-1/2}z
\le \|z\|_2^2.
\]
Since $F_{i,\varepsilon}$ is complex symmetric,
Takagi factorization gives
$\|F_{i,\varepsilon}\|_\infty\le1$.
Consequently,
\[
\|F_{1,\varepsilon}\otimes F_{2,\varepsilon}\|_\infty
\le1,
\]
and hence
\[
|z^T(F_{1,\varepsilon}\otimes F_{2,\varepsilon})z|
\le\|z\|_2^2.
\]
Taking
$z=(D_{1,\varepsilon}\otimes
D_{2,\varepsilon})^{1/2}c$
yields
\[
|c^T(Z_1\otimes Z_2)c|
\le c^*(D_{1,\varepsilon}\otimes
D_{2,\varepsilon})c.
\]
Letting $\varepsilon\downarrow0$ proves~\eqref{eq:contract}.
\end{proof}

\subsubsection*{Positive definiteness in mixed directions}

\begin{theorem}[Positive definiteness in mixed directions]\label{thm:mixed}
Let $1\le p<2$, and suppose normalized invertible matrices $X_i\in K_i\subset M_{n_i}(\C)$ are local minima of $f_p$. Then the projective Hessian of $f_p$ at $X_1\otimes X_2$ is positive definite on $V_1\otimes V_2$, without any nondegeneracy assumption on the factor minima.
\end{theorem}
\begin{proof}
We retain the coefficient-comparison gaps to exclude nonzero directions of zero curvature. If either tangent space is zero, the conclusion is vacuous. Otherwise, put
$X=X_1\otimes X_2$ and write the positive diagonal factors as
$X_1=\diag(s_i)$ and $X_2=\diag(t_k)$. For $Y\in V_1\otimes V_2$, let $c\in\C^{d_1d_2}$ be its coefficient vector in the tensor basis and write
$Y=H+iJ$ with $H,J$ Hermitian. These components need not be tangent directions.

Lemma~\ref{lem:scalar} gives the nonnegative remainder
\begin{equation}\label{eq:retainedgap}
\begin{aligned}
 R(Y)={}&\sum_{i,j,k,l}
 \bigl[m_p(s_it_k,s_jt_l)-g_p(s_i,s_j)g_p(t_k,t_l)+e_p(s_i,s_j)e_p(t_k,t_l)\bigr]|H_{ik,jl}|^2\\
 &+\sum_{i,j,k,l}
 \bigl[a_p(s_it_k,s_jt_l)-g_p(s_i,s_j)g_p(t_k,t_l)-e_p(s_i,s_j)e_p(t_k,t_l)\bigr]|J_{ik,jl}|^2.
\end{aligned}
\end{equation}
Here $1\le i,j\le n_1$ and $1\le k,l\le n_2$.
The first bracket is nonnegative and the second is strictly positive, so
$R(Y)\ge0$, with $R(Y)>0$ whenever $J\ne0$.

Pairing transposed entries as in Lemma~\ref{lem:hessian} gives the exact decomposition
\begin{align}\label{eq:mixed-exact}
b_X(Y)={}&c^*(G_1\otimes G_2)c-\operatorname{Re}\bigl(c^T(Z_1\otimes Z_2)c\bigr)-q_1q_2\|c\|_2^2+R(Y).
\end{align}
The first two forms have weights
$g_p(s_i,s_j)g_p(t_k,t_l)\mp e_p(s_i,s_j)e_p(t_k,t_l)$ on $H,J$, respectively. Their differences from the product Hessian coefficients are exactly the gaps defining $R$.

Using $G_i=q_iI_{d_i}+D_i$ and Lemma~\ref{lem:takagi}, we obtain
\begin{equation}\label{eq:mixed-gap}
b_X(Y)\ge c^*(q_1I_{d_1}\otimes D_2+q_2D_1\otimes I_{d_2})c+R(Y)\ge0.
\end{equation}
Suppose $b_X(Y)=0$. Since $q_i>0$ and $D_i\ge0$, the first term forces $c\in\ker D_1\otimes\ker D_2$, and the second forces $J=0$. Hence $Y=Y^*$ and $c^*(D_1\otimes D_2)c=0$. Lemma~\ref{lem:takagi} gives $c^T(Z_1\otimes Z_2)c=0$. On the other hand, the definitions of $Z_i$ and Hermiticity of $Y$ give
\[
c^T(Z_1\otimes Z_2)c
=\sum_{i,j,k,l}e_p(s_i,s_j)e_p(t_k,t_l)Y_{ik,jl}Y_{jl,ik}
=\sum_{i,j,k,l}e_p(s_i,s_j)e_p(t_k,t_l)|Y_{ik,jl}|^2.
\]
Every weight is strictly positive, so $Y=0$. Thus the Hessian is positive definite, and compactness of the mixed unit sphere gives a uniform positive lower bound.
\end{proof}

\subsubsection*{From mixed curvature to local additivity}

A nonnegative Hessian does not settle local minimality along flat factor directions. We instead compare the actual factor increments with the cost of a mixed perturbation. The following gradient estimate bounds its linear term by those increments, allowing positive mixed curvature to absorb it.

\begin{lemma}[Gradient controlled by the increment]\label{ext:lem:gradient}
Let $F$ be a $C^2$ function on a finite-dimensional smooth Riemannian manifold, and suppose $x$ is a local minimum with $q= F(x)$.  There are a neighborhood of $x$ and a constant $C>0$ such that
\begin{equation}\label{ext:eq:gradbound}
 \norm{\nabla F(u)}_2^2\le C(F(u)-q).
\end{equation}
\end{lemma}
\begin{proof}
Choose local coordinates centered at $x$, and let
$\widetilde F$ be the coordinate expression of $F$.
On a sufficiently small ball $B$ centered at zero,
we have $\widetilde F\ge q$, and
$\nabla\widetilde F$ is $L$-Lipschitz for some $L>0$,
since $F$ is $C^2$.

As $\nabla\widetilde F(0)=0$, for $\xi$ sufficiently
close to zero,
\[
\eta=\xi-L^{-1}\nabla\widetilde F(\xi)
\]
lies in $B$. The descent estimate gives
\[
q\le\widetilde F(\eta)
\le\widetilde F(\xi)
-\frac{1}{2L}\|\nabla\widetilde F(\xi)\|_2^2.
\]
The coordinate and Riemannian gradient norms
are uniformly equivalent on a smaller neighborhood,
which yields~\eqref{ext:eq:gradbound}.
\end{proof}

\begin{definition}[Projectively strict local minimum]
\label{def:projectively-strict}
A local minimum $X\in S(K)$ of $f_p$
is \emph{projectively strict} if there exists
$\delta>0$ such that
\[
f_p\!\left(
\frac{X+H}{\sqrt{1+\|H\|_2^2}}
\right)>f_p(X)
\qquad(H\in V_X,\ 0<\|H\|_2<\delta).
\]
\end{definition}

\begin{theorem}[Invertible local additivity]\label{thm:positive}
Let $1/2\le\alpha<1$, set $p=2\alpha$, and let $K_i\subset M_{n_i}(\C)$ be finite-dimensional complex-linear subspaces. If normalized invertible $X_i\in K_i$ are local minima of $f_p$, then $X_1\otimes X_2$ is a local minimum of $f_p$ on $S(K_1\otimes K_2)$. If both factor minima are projectively strict, then the product minimum is projectively strict. If both are nondegenerate, then so is the product.
\end{theorem}

\begin{proof}
Set $p=2\alpha$ and $q_i= f_p(X_i)>0$.
If either $K_i$ is one-dimensional, the result
follows from multiplicativity. Otherwise, both
tangent spaces are nonzero.

Every unit matrix $Z$ sufficiently close to
$X_1\otimes X_2$ admits, after a phase choice,
a decomposition
\[
Z=\frac{U\otimes V+W}{\sqrt{1+\|W\|_2^2}},
\qquad
W\in(K_1\cap U^\perp)\otimes(K_2\cap V^\perp),
\]
where $U,V$ are normalized and close to $X_1,X_2$.
Indeed, the Schmidt decomposition in the Hilbert-space tensor product
$K_1\otimes K_2$, with the inner products $\langle Y,Z\rangle=\Tr(Y^*Z)$, is
\[
 Z=\sum_r\lambda_r U^{(r)}\otimes V^{(r)},\qquad
 \lambda_1\ge\lambda_2\ge\cdots\ge0,\quad
 \sum_r\lambda_r^2=1,
\]
where the $U^{(r)}$ and $V^{(r)}$ form orthonormal systems.
Near $X_1\otimes X_2$, the leading coefficient $\lambda_1$ is simple
and positive, and its Schmidt vectors can be chosen smoothly after
fixing phases. Taking
\[
 U= U^{(1)},\quad V= V^{(1)},\qquad
 W=\lambda_1^{-1}\sum_{r\ge2}\lambda_r U^{(r)}\otimes V^{(r)}
\]
gives the indicated mixed-space membership and
$\lambda_1=(1+\|W\|_2^2)^{-1/2}$, hence the asserted decomposition.

Write
\[
\delta_1= f_p(U)-q_1\ge0,
\qquad
\delta_2= f_p(V)-q_2\ge0.
\]
For invertible $U$, define
\[
J(U)= U(U^*U)^{(p-2)/2}.
\]
Then
\[
df_p(U)[H]=p\operatorname{Re}\langle J(U),H\rangle,
\qquad
J(U\otimes V)=J(U)\otimes J(V).
\]
Let $\Gamma_1(U),\Gamma_2(V)$ be the factor projective gradients: the orthogonal
projections of $p\,J(U),p\,J(V)$ onto $K_1\cap U^\perp,K_2\cap V^\perp$,
respectively. Since $W$ belongs to the mixed space,
\begin{equation}\label{eq:mixed-differential}
df_p(U\otimes V)[W]
=\frac1p\operatorname{Re}\langle \Gamma_1(U)\otimes \Gamma_2(V),W\rangle.
\end{equation}
By Lemma~\ref{ext:lem:gradient}, locally
$\|\Gamma_1(U)\|_2^2\le C_1\delta_1$ and $\|\Gamma_2(V)\|_2^2\le C_2\delta_2$.
Consequently,
\[
|df_p(U\otimes V)[W]|
\le C\sqrt{\delta_1\delta_2}\|W\|_2
\]
for some $C>0$.

Now define
\[
\Phi(U,V,W)
= f_p\left(
\frac{U\otimes V+W}{\sqrt{1+\|W\|_2^2}}
\right).
\]
Using smooth local orthonormal frames for the mixed spaces,
Theorem~\ref{thm:mixed} and continuity give
$\kappa>0$ such that the $W$-Hessian of
$\Phi$ is bounded below by $2\kappa I$
throughout a sufficiently small neighborhood.
Taylor's formula therefore gives
\[
f_p(Z)-q_1q_2
\ge q_2\delta_1+q_1\delta_2+\delta_1\delta_2
-C\sqrt{\delta_1\delta_2}\|W\|_2+\kappa\|W\|_2^2.
\]
Shrink the neighborhood so that $C\|W\|_2\le\sqrt{q_1q_2}$.
The weighted arithmetic--geometric mean inequality then gives
\[
C\sqrt{\delta_1\delta_2}\|W\|_2
\le\frac12(q_2\delta_1+q_1\delta_2),
\]
and hence
\[
f_p(Z)-q_1q_2
\ge\frac{q_2}{2}\delta_1+\frac{q_1}{2}\delta_2
+\kappa\|W\|_2^2\ge0.
\]
Thus $X_1\otimes X_2$ is a local minimum.
If both factor minima are projectively strict,
equality forces $U,V$ to represent $X_1,X_2$
and $W=0$, proving projective strictness.

If both factor minima are nondegenerate, their increments satisfy
$\delta_i\ge c_i\|u_i\|_2^2$ in local projective coordinates $u_i$,
for some $c_i>0$. Fixing phases and a smooth orthonormal frame for
the mixed spaces, the map $(U,V,W)\mapsto[Z]$ has differential
\[
(H_1,H_2,Y)\longmapsto
H_1\otimes X_2+X_1\otimes H_2+Y
\]
at $(X_1,X_2,0)$. By~\eqref{eq:tangentdecomp}, this is an orthogonal
isomorphism onto the product projective tangent space. These parameters
therefore give local coordinates, and the lower bound above is a
positive quadratic lower bound in those coordinates. The product
Hessian is consequently positive definite.
\end{proof}

The theorem applies to channel inputs represented by invertible matrices, including entangled joint perturbations. Flat factor directions persist in the single-factor product sectors, so degenerate factors need not yield quadratic growth.

\subsection{Singular inputs above one half}\label{app:singular}
At a rank-deficient matrix, arbitrarily small perturbations can create new singular values, so $f_p$ need not have an ordinary Hessian. We therefore use a uniform quadratic lower bound on the change in the objective.
\begin{definition}[Local quadratic growth]\label{def:qg}
For a fixed $p>0$, a normalized $X\in K$ has local quadratic
growth for $f_p$ if there exist
$c,\delta>0$ such that
\begin{equation}\label{ext:eq:qg}
 f_p\!\left(\frac{X+H}{\sqrt{1+\|H\|_2^2}}\right)
 \ge f_p(X)+c\|H\|_2^2,
 \qquad H\in V_X,\quad \|H\|_2<\delta.
\end{equation}
\end{definition}
Local quadratic growth is stronger than strict local minimality. At an
invertible critical point, it is equivalent to positive definiteness of the
projective Hessian; at a singular point, the definition does not require a
Hessian.

For $1<p<2$, singular values created at first order contribute positive terms of order $|t|^p$, which dominate $t^2$. Only directions without this contribution require a curvature test. A compactness argument makes this separation uniform over nearby directions, giving a criterion preserved under tensor products.

\subsubsection*{Rank creation and regular curvature}
We define the regular curvature for $1\le p<2$ so that the same notation
will also be available at the endpoint in
Section~\ref{sec:singular-endpoint}. The quadratic-growth criterion
proved below requires $1<p<2$.

For $1\le p<2$, let $K\subset M_{m,n}(\C)$ and let
$X\in S(K)$ have rank $r$.
For an ambient perturbation $H$, write in singular-value coordinates
\begin{equation}\label{ext:eq:blocks}
 X=\begin{pmatrix}S&0\\0&0\end{pmatrix},\quad
 S=\diag(s_1,\ldots,s_r)>0,\quad
 H=\begin{pmatrix}H_{11}&H_{12}\\H_{21}&H_{22}\end{pmatrix}.
\end{equation}
Here $H_{11}\in M_r(\C)$, $H_{12}\in M_{r,n-r}(\C)$,
$H_{21}\in M_{m-r,r}(\C)$, and $H_{22}\in M_{m-r,n-r}(\C)$.

Let $P,R$ project onto the left and right supports of $X$, and write
$P^\perp=I-P$, $R^\perp=I-R$. The map $\Delta_X(H)=P^\perp HR^\perp$
keeps only the lower-right block $H_{22}$. Write
\[
 L_X=\{H\in K:\Delta_X(H)=0\},\qquad W_X=L_X\cap V_X.
\]
Thus $W_X$ consists of the tangent directions with $H_{22}=0$.
With $q=f_p(X)$, extend $A_X,C_X,b_X$ by the \emph{regular} formulas below;
sums over $k$ range through the appropriate null-space coordinates.
\begin{align}\label{ext:eq:regular}
 A_X(H)&=\sum_{i,j\leq r}g_p(s_i,s_j)|(H_{11})_{ij}|^2
 +\sum_{i\leq r,k}s_i^{p-2}|(H_{12})_{ik}|^2
 +\sum_{k,i\leq r}s_i^{p-2}|(H_{21})_{ki}|^2,\\
 C_X(H)&=\sum_{i,j\leq r}e_p(s_i,s_j)(H_{11})_{ij}(H_{11})_{ji},\nonumber\\
 b_X(H)&= A_X(H)-\operatorname{Re} C_X(H)-q\norm{H}_2^2.\nonumber
\end{align}
The coefficients $g_p$ and $e_p$ are those of~\eqref{eq:ge}. The null--null
block $H_{22}$ contributes to $b_X$ only through the normalization term; the
unnormalized regular curvature depends on $H_{11},H_{12},H_{21}$.
At an invertible point, these forms agree with those used in
Subsection~\ref{sec:positive}, and
$b_X(H)=p^{-1}D_H^2f_p(X)$ for $H\in V_X$.
At a singular point, $b_X$ records only the regular curvature;
the newly created singular values are treated separately.

The $r$ singular values that remain separated from zero near $X$
form the positive spectral cluster. Their $p$th-power sum is smooth and
has the expansion
\begin{equation}\label{ext:eq:cluster}
 \sum_{j=1}^r\sigma_j(X+H)^p=q+p\operatorname{Re}\Tr(S^{p-1}H_{11})
 +\frac p2\bigl(A_X(H)-\operatorname{Re} C_X(H)\bigr)+O(\norm{H}_2^3).
\end{equation}
Applying the spectral-trace formula to the positive cluster of
$(X+H)(X+H)^*$ gives~\eqref{eq:ge} on the support and the coefficients
$(p/2)s_i^{p-2}$ for the support--null blocks $H_{12}$ and $H_{21}$. Spectral
separation also makes the remainder uniform as $H\to0$.

For mixed support--null pairs we use the regular coefficients
\begin{equation}\label{ext:eq:zero}
 g_p(s,0)= g_p(0,s)= s^{p-2},\qquad
 e_p(s,0)= e_p(0,s)=0\qquad(s>0).
\end{equation}
For $p>1$, these values are the limits of the positive-spectrum
coefficients. At $p=1$, $e_1(s,0)=0$ is a convention for the regular
curvature, rather than the positive-spectrum limit. We set both
coefficients at $(0,0)$ to zero when restricting to directions whose
null--null block vanishes.

If $H\in W_X$ and $t\in\R$ is sufficiently small, the Schur complement
of $S+tH_{11}$ is
\begin{equation}\label{ext:eq:schur}
 -t^2H_{21}(S+tH_{11})^{-1}H_{12}.
\end{equation}
Block elimination therefore places $X+tH$ at distance $O(t^2)$ from
the rank-$r$ matrices. Its small singular values are $O(t^2)$ and
contribute $O(|t|^{2p})$ to $f_p$. This contribution is $o(t^2)$ for
$p>1$, but can be quadratic for $p=1$. This explains the different tensor-product results at and above the singular endpoint.

\subsubsection*{A quadratic-growth criterion}

For $1<p<2$, $f_p$ is differentiable at every matrix. Write $H_{11}$ for the
support block of $H$. The first variation in a tangent direction $H$ is
$p\operatorname{Re}\Tr(S^{p-1}H_{11})$. At a local minimum this vanishes, and testing
both $H$ and $iH$ in the complex tangent space gives
\begin{equation}\label{ext:eq:stationary}
 \Tr(S^{p-1}H_{11})=0\qquad(H\in V_X).
\end{equation}

For $H\in W_X$, the small-singular-value contribution is
$O(|t|^{2p})=o(t^2)$. Combining~\eqref{ext:eq:cluster} with stationarity
and the sphere normalization gives
\begin{equation}\label{ext:eq:ray}
 f_p\!\left(\frac{X+tH}{\sqrt{1+t^2\norm{H}_2^2}}\right)
 =q+\frac p2 b_X(H)t^2+o(t^2)\quad(H\in W_X).
\end{equation}

\begin{lemma}[Uniform quadratic-growth criterion]\label{ext:lem:qg}
Let $1<p<2$ and $X\in S(K)$. Local quadratic
growth~\eqref{ext:eq:qg} is equivalent to stationarity~\eqref{ext:eq:stationary}
and positive definiteness of $b_X$ on the real vector space underlying
$W_X$. The positivity condition is vacuous when $W_X=\{0\}$.
\end{lemma}
\begin{proof}
Necessity follows from differentiability and~\eqref{ext:eq:ray}: a
quadratic-growth constant $c>0$ implies
$b_X(H)\ge(2c/p)\|H\|_2^2$ on $W_X$.

For sufficiency, suppose that no uniform lower bound holds. There are
perturbations $H_k=\varepsilon_k Y_k\in V_X$ with
$\varepsilon_k\downarrow0$ and $\|Y_k\|_2=1$ for which the normalized
objective increment divided by $\varepsilon_k^2$ is less than $1/k$.
Passing to a subsequence gives $Y_k\to Y\in V_X$, with $\|Y\|_2=1$.
By stationarity and~\eqref{ext:eq:cluster}, the normalized
positive-cluster increment divided by $\varepsilon_k^2$ is
$(p/2)b_X(Y_k)+O(\varepsilon_k)$.

If $\Delta_X(Y)\ne0$, choose a positive singular value $a$ of
$\Delta_X(Y)$. First-order perturbation of the zero singular-value
cluster gives a small singular value
$\varepsilon_k(a+o(1))$ along $X+\varepsilon_k Y$. Singular values
are Lipschitz in the perturbation, so replacing $Y$ by $Y_k$ changes
this value by at most
$\varepsilon_k\|Y_k-Y\|_2=o(\varepsilon_k)$.
Its $p$th power, after sphere normalization and division by
$\varepsilon_k^2$, tends to $+\infty$, whereas the positive-cluster
quotient stays bounded.

If $\Delta_X(Y)=0$, then $Y\in W_X$ and the positive-cluster quotient
converges to $(p/2)b_X(Y)>0$. The remaining singular values contribute
nonnegatively. Both cases contradict the choice of $H_k$, proving
a uniform quadratic lower bound.
\end{proof}

\Needspace{12\baselineskip}
\subsubsection*{Regular curvature under tensor products}
\begin{lemma}[Product-kernel inclusion]\label{ext:lem:kernel}
Let $X_i\in S(K_i)$, $i=1,2$, and set $X= X_1\otimes X_2$.
For $Y\in K_1\otimes K_2$,
\begin{equation}\label{ext:eq:kernel}
 \Delta_X(Y)=0\quad\Longrightarrow\quad Y\in L_{X_1}\otimes L_{X_2}.
\end{equation}
\end{lemma}
\begin{proof}
Write $P_i,R_i$ for the support projections of $X_i$, so that the
product support projections are $P_1\otimes P_2$ and
$R_1\otimes R_2$. The ranges of $P_1^\perp\otimes I$ and
$R_1^\perp\otimes I$ lie in the corresponding product null spaces.
Thus $\Delta_X(Y)=0$ implies
$(\Delta_{X_1}\otimes\operatorname{id})Y=0$. Interchanging the factors also gives
$(\operatorname{id}\otimes\Delta_{X_2})Y=0$.

On $K_1\otimes K_2$, the kernels of these two maps are
$L_{X_1}\otimes K_2$ and $K_1\otimes L_{X_2}$, respectively.
Their intersection is $L_{X_1}\otimes L_{X_2}$.
\end{proof}
The inclusion can be strict: tensoring a $H_{12}$ block with a $H_{21}$ block may
create a product null--null block even though both factor null--null
blocks vanish.

Zero-padding embeds rectangular matrices isometrically into square
matrices and preserves singular values. Fix $1\le p<2$.
The regular coefficients satisfy
\[
0\le g_p(s,u)\le s^{p-2}\qquad(s>0,\ u\ge0).
\]
Indeed, setting $r=u/s$ gives
$g_p(s,u)=s^{p-2}(1-r^p)/(1-r^2)$; the ratio is at most one
on either side of $r=1$, where its continuous value is $p/2$.

For $X=X_1\otimes X_2$, let $\Delta_X(Y)=0$, and let $s_i,t_k$
be the factor singular values, including padded zeros. Pair transposed
entries and write $Y=H+iJ$, with $H,J$ Hermitian. When both product
singular values $s_it_k,s_jt_l$ are positive, Lemma~\ref{lem:scalar}
applies. If exactly one is positive, say $s_it_k>0$ and $s_jt_l=0$,
the regular convention and the bound above give
\[
e_p(s_it_k,s_jt_l)=e_p(s_i,s_j)e_p(t_k,t_l)=0,
\qquad
g_p(s_it_k,0)\ge g_p(s_i,s_j)g_p(t_k,t_l).
\]
If both product singular values vanish, the corresponding entries
$Y_{ik,jl},Y_{jl,ik}$ vanish because $\Delta_X(Y)=0$.
Summing these comparisons yields
\begin{equation}\label{ext:eq:entrywise}
 A_X(Y)-\operatorname{Re} C_X(Y)
 \geq \sum_{ij,kl}g_p(s_i,s_j)g_p(t_k,t_l)|Y_{ik,jl}|^2
 -\operatorname{Re}\sum_{ij,kl}e_p(s_i,s_j)e_p(t_k,t_l)Y_{ik,jl}Y_{jl,ik}.
\end{equation}
Thus the regular-curvature comparison holds throughout $1\le p<2$,
including $p=1$ under the convention~\eqref{ext:eq:zero}.

\begin{theorem}[Quadratic growth at arbitrary rank]\label{ext:thm:singular}
Let $1/2<\alpha<1$, set $p=2\alpha$, and let $K_i\subset M_{m_i,n_i}(\C)$ be finite-dimensional complex-linear subspaces. If normalized $X_i\in K_i$ have local quadratic growth for $f_p$, then $X_1\otimes X_2$ has local quadratic growth on $S(K_1\otimes K_2)$, with no rank restrictions.
\end{theorem}
\begin{proof}
Put $p= 2\alpha$, $X= X_1\otimes X_2$, $q_i= f_p(X_i)$,
$r_i= \rank X_i$, $L_i= L_{X_i}$, and $W_i= W_{X_i}$.
Lemma~\ref{ext:lem:qg} gives factor stationarity and positive definiteness
of $b_{X_i}$ on $W_i$. For $T\in W_i$, let $c$ be its coefficient
vector in an orthonormal complex basis and define
\[
 A_{X_i}(T)=c^*G_ic,\quad C_{X_i}(T)=c^TZ_ic,\quad
 D_i= G_i-q_iI.
\]
Testing every complex phase in the positive form $b_{X_i}$ gives
$D_i>0$ and $|c^TZ_ic|<c^*D_ic$ for $c\ne0$. For
$Y\in W_1\otimes W_2$ with $\Delta_X(Y)=0$, let $c$ now be its
coefficient vector in the induced tensor basis. Inequality~\eqref{ext:eq:entrywise} and Lemma~\ref{lem:takagi} give
\begin{align}\label{ext:eq:mixed}
 b_X(Y)&\geq c^*(G_1\otimes G_2)c-\operatorname{Re}\bigl(c^T(Z_1\otimes Z_2)c\bigr)-q_1q_2\norm{c}_2^2\\
 &\geq c^*(q_1I\otimes D_2+q_2D_1\otimes I)c>0\qquad(Y\ne0).\nonumber
\end{align}
If either $W_i$ is zero, the mixed sector is absent.

For a general $Y\in W_X$, Lemma~\ref{ext:lem:kernel} and the identities $L_i=\C X_i\oplus W_i$ give the orthogonal decomposition
\begin{equation}\label{ext:eq:decomp}
 Y=H_1\otimes X_2+X_1\otimes H_2+Y_{12},
 \quad H_i\in W_i,\quad Y_{12}\in W_1\otimes W_2.
\end{equation}
Each single-factor summand has zero product null--null block; hence so
does $Y_{12}$. The single-factor contributions to $b_X$ are
$q_2b_{X_1}(H_1)$ and $q_1b_{X_2}(H_2)$. The cross terms vanish by
orthogonality and stationarity. Indeed, the coefficient homogeneity
identities, for $\lambda>0$,
\[
 g_p(\lambda s,\lambda u)=\lambda^{p-2}g_p(s,u),\qquad
 e_p(\lambda s,\lambda u)=\lambda^{p-2}e_p(s,u)
\]
reduce each regular-curvature contraction containing a diagonal
factor $X_i$ to a multiple of the stationarity trace. For
$H\in W_i$, write $H_{11}$ for its support block and $s_j$ for
the positive singular values of $X_i$. Then
\[
 \sum_{j\leq r_i}s_j^{p-1}(H_{11})_{jj}=0,
\]
or its conjugate, by factor stationarity. Outside the positive support,
the diagonal factor is zero. For a simple mixed tensor $T_1\otimes T_2$,
each contraction with $H_1\otimes X_2$ contains the stationarity trace of
$T_2$; the other factor sector is analogous. The cross term between the
two single-factor sectors contains both stationarity traces. By
linearity, this also covers general $Y_{12}$. The normalization cross
terms vanish by orthogonality. Consequently,
\[
 b_X(Y)=q_2b_{X_1}(H_1)+q_1b_{X_2}(H_2)+b_X(Y_{12}).
\]
Combining this identity with~\eqref{ext:eq:mixed} proves positive
definiteness of $b_X$ on $W_X$.

It remains to verify product stationarity. Choose thin singular-value decompositions $X_i=U_iS_iR_i^*$,
with $S_i>0$ diagonal. The first-variation matrices
$U_iS_i^{p-1}R_i^*$, extended by zero on the null blocks, form the factors of the product first-variation matrix.
Every sector of the full projective tangent decomposition~\eqref{eq:tangentdecomp}
contains a factor on which the corresponding first variation vanishes.
The product is therefore stationary. Lemma~\ref{ext:lem:qg} gives local
quadratic growth, including for perturbations that change rank.
\end{proof}

\begin{corollary}
Theorem~\ref{ext:thm:singular} extends to any finite number of factors and to local quadratic growth for $H_\alpha$, $1/2<\alpha<1$.
\end{corollary}
\begin{proof}
Iterate Theorem~\ref{ext:thm:singular} and use~\eqref{eq:defH}.
\end{proof}

\section{The singular endpoint: \texorpdfstring{$\alpha=1/2$}{alpha = 1/2}}\label{sec:singular-endpoint}
\subsection{Failure of local additivity}\label{app:endpoint}
At $p=1$, the objective is $f_1(X)=\|X\|_1$. When
$H_{22}=0$, the small singular values created by the Schur complement are
$O(t^2)$ and may contribute at the same order as the regular
curvature. The regular quadratic form alone therefore need not determine
local quadratic growth. Retain the block notation and the regular form
$b_X$ from~\eqref{ext:eq:blocks}--\eqref{ext:eq:regular}.

Under the regular convention~\eqref{ext:eq:zero}, if $H_{22}=0$ and $\Tr H_{11}=0$, then
\begin{equation}\label{ext:eq:endpoint}
 f_1\!\left(\frac{X+tH}{\sqrt{1+t^2\norm{H}_2^2}}\right)
 =q+t^2\left[\frac12b_X(H)+\norm{H_{21}S^{-1}H_{12}}_1\right]+o(t^2).
\end{equation}
The block-elimination matrices are $I+O(|t|)$, so they distort singular
values by factors $1+O(|t|)$. The small singular values are therefore
$t^2\sigma_j(H_{21}S^{-1}H_{12})+o(t^2)$. Adding their sum to the positive-cluster
expansion~\eqref{ext:eq:cluster} and normalizing gives~\eqref{ext:eq:endpoint}.

For $H_{22}\ne0$, the first-order term is
\begin{equation}\label{ext:eq:endfirst}
 t\operatorname{Re}\Tr H_{11}+|t|\norm{H_{22}}_1.
\end{equation}
A positive cusp $|t|\|H_{22}\|_1$ can offset a nonzero regular first
variation; local minimality need not imply $\Tr H_{11}=0$ on the full tangent
space. Even when the trace vanishes, the term $\|H_{21}S^{-1}H_{12}\|_1$ can
offset negative regular curvature. We will show that this can give quadratic growth in one factor and fail in its tensor square.

\begin{theorem}[Failure of local additivity at the singular endpoint]\label{end:thm:main}
There exist a finite $d$, a complex-linear subspace $K\subset M_d(\mathbb C)$,
and a normalized singular $X\in K$ such that $X$ has local quadratic
growth for $\|\cdot\|_1$, whereas $X\otimes X$ is not a local minimum
on $S(K\otimes K)$.
\end{theorem}

The proof has two steps. We first convert a suitable tensor trace-norm
gap into a local instability. We then use the auxiliary matrix space
constructed in Appendix~\ref{app:input} to obtain this gap.

\subsubsection*{The endpoint growth modulus}
Throughout the endpoint construction, $p=1$ and all traces are unnormalized.

\begin{definition}[Quadratic-growth modulus]\label{end:def:mu}
Let $K\subset M_d(\C)$ be a complex-linear subspace and $X\in S(K)$.
The quadratic-growth modulus is
\begin{equation}\label{end:eq:mu}
 \mu_X=\liminf_{\substack{H\to0\\H\in V_X,\ H\ne0}}
 \frac{\|X+H\|_1/\sqrt{1+\|H\|_2^2}-\|X\|_1}{\|H\|_2^2}.
\end{equation}
The condition $\mu_X>0$ is equivalent to local quadratic growth in Definition~\ref{def:qg}.
\end{definition}

We will construct a factor with $\mu_X>0$ and a tensor direction giving $\mu_{X\otimes X}<0$.

\subsubsection*{From norm estimates to a local counterexample}
The following construction turns the norm gap into a local instability. Support--kernel couplings supply the stabilizing one-copy term, while a correlated tensor perturbation replaces its factor bound by the smaller witness norm.

Appendix~\ref{end:sec:identities} proves the block identities used in the proof below.

\begin{proposition}[A criterion for a local counterexample]\label{end:prop:localization}
Let $m\ge n$ be positive integers and $0<L\le n$. Suppose a
complex-linear subspace $E\subset M_{m,n}(\C)$ satisfies
$\|Y\|_1^2\ge L\|Y\|_2^2$ for all $Y\in E$.
If there exists $W\in E\otimes E$ with $\|W\|_2=1$ and
\begin{equation}\label{end:eq:criterion}
 \nu=\|W\|_1^2<L^2-\frac{(n-L)^2}{2},
\end{equation}
then there exist a positive integer $d$, a complex-linear subspace
$K\subset M_d(\C)$, and a normalized singular $X\in K$
such that $\mu_X>0$ and $\mu_{X\otimes X}<0$.
\end{proposition}
\begin{proof}
The construction uses $c<L$ to leave a positive factor margin and large $N$ to suppress finite-parameter corrections without closing the tensor gap.

\paragraph{The singular block model.}\label{end:sec:single}

Choose $c$ with $0<c<L$ and
\[
 \nu<c^2-\frac{(n-c)^2}{2}.
\]
Such a choice exists by continuity and~\eqref{end:eq:criterion}; since
$L\le n$, it also satisfies $c<n$. We will use a positive integer $N$
and positive parameters $s,a,b,\lambda$, specified below.

Use five coordinate blocks of sizes $n^2,m,n,N,mn$, in that order, so
$d=n^2+m+n+N+mn$. The first four blocks form the support and the fifth
is the kernel. Require
\begin{equation}\label{end:eq:normalize}
 n^2s^2+(m+n)a^2+Nb^2=1,
\end{equation}
and define
\begin{equation}\label{end:eq:X}
 X= \diag(sI_{n^2},aI_m,aI_n,bI_N,0_{mn}),\qquad
 q= \|X\|_1=n^2s+(m+n)a+Nb.
\end{equation}

For $Y,Z\in E$, define
\begin{equation}\label{end:eq:H}
 H(Y,Z)= 
 \begin{pmatrix}
 0&0&0&0&I_n\otimes Y^T\\
 0&0&\lambda(Y+Z)&0&0\\
 0&0&0&0&0\\
 0&0&0&0&0\\
 Z\otimes I_n&0&0&0&0
 \end{pmatrix},\qquad
 K= \C X\oplus\{H(Y,Z):Y,Z\in E\}.
\end{equation}
The parametrization is complex linear and injective, and its zero diagonal blocks give $V_X=\{H(Y,Z):Y,Z\in E\}$. Its $\|\cdot\|_2$ norm is
\begin{equation}\label{end:eq:Hnorm}
 \|H(Y,Z)\|_2^2
 =\lambda^2\|Y+Z\|_2^2+n\bigl(\|Y\|_2^2+\|Z\|_2^2\bigr).
\end{equation}
Every tangent direction has zero kernel--kernel block and zero support
trace, so its first-order $\|\cdot\|_1$ variation vanishes. Blocks 1 and 5
produce the positive term $s^{-1}\|Y\|_1\|Z\|_1$ through the
support--kernel couplings. The coupling between blocks 2 and 3 tunes the
coefficient of $\|Y+Z\|_2^2$. The unperturbed fourth block supplies the
parameter freedom used below to make $qa$ large and $qs$ small while
retaining $\|X\|_2=1$.

\paragraph{The one-copy expansion.}
Blocks 1 and 5 form one component, blocks 2 and 3 another;
block 4 is unchanged.
Set $H= H(Y,Z)$ and define
\begin{equation}\label{end:eq:gamma}
\begin{split}
 \gamma_X(Y,Z)= {}&\frac n2(s^{-1}-q)
 \bigl(\|Y\|_2^2+\|Z\|_2^2\bigr)-\lambda^2\left(\frac q2-\frac1{4a}\right)\|Y+Z\|_2^2
 +s^{-1}\|Y\|_1\|Z\|_1.
\end{split}
\end{equation}
Applying~\eqref{end:eq:externalexp} and~\eqref{end:eq:triangular},
then using
\[
 (1+\|H\|_2^2)^{-1/2}
 =1-\frac12\|H\|_2^2+O(\|H\|_2^4),
\]
gives the normalized expansion
\begin{equation}\label{end:eq:oneexp}
 \frac{\|X+H\|_1}{\sqrt{1+\|H\|_2^2}}-q
 =\gamma_X(Y,Z)+O(\|H\|_2^4).
\end{equation}
For fixed positive parameters, the remainder is uniform over $V_X$ by
the estimates in Appendix~\ref{end:sec:identities} and~\eqref{end:eq:Hnorm}. The function
$\gamma_X$ is homogeneous of degree two but need not be a quadratic
form, since $\|Y\|_1\|Z\|_1$ need not be a quadratic polynomial.
We therefore estimate it directly.

\paragraph{Parameters and factor growth.}
Fix $a= 1/\sqrt{2(m+n)}$. For sufficiently large integers $N$, set
\begin{equation}\label{end:eq:finiteparams}
 s= N^{-1},\qquad
 b= \sqrt{\frac{1/2-n^2/N^2}{N}}.
\end{equation}
These parameters satisfy~\eqref{end:eq:normalize}. As $N\to\infty$,
$q/\sqrt N\to1/\sqrt2$, so $qa\to\infty$ and $qs\to0$. Define
\begin{equation}\label{end:eq:tp}
 \lambda^2= \frac{n+c}{2sq}.
\end{equation}
This sets the limiting coefficient of $\|Y+Z\|_2^2$ in $s\gamma_X$ to $-(n+c)/4$.
Set
\[
 \beta_0= \min\left\{\frac{n-c}{4},\frac{L-c}{2}\right\}>0.
\]

Set $u= \|Y\|_2$ and $v= \|Z\|_2$. The assumed factor bound gives
$\|Y\|_1\|Z\|_1\ge Luv$, and $\|Y+Z\|_2^2\le(u+v)^2$.
For all sufficiently large $N$, we have $qa>1/2$ and
\[
 0\le s\lambda^2\left(\frac q2-\frac1{4a}\right)
 =\frac{n+c}{4}\left(1-\frac1{2qa}\right)
 \le\frac{n+c}{4}.
\]
Equation~\eqref{end:eq:gamma} therefore implies
\begin{align}
 s\gamma_X(Y,Z)
 &\ge\frac n2(1-qs)(u^2+v^2)-\frac{n+c}{4}(u+v)^2+Luv\notag\\
 &=\frac{n-c}{4}(u-v)^2+(L-c)uv-\frac{nqs}{2}(u^2+v^2)\notag\\
 &\ge\left(\beta_0-\frac{nqs}{2}\right)(u^2+v^2).\label{end:eq:scalarbound}
\end{align}
The last inequality uses $u^2+v^2=(u-v)^2+2uv$.
Since $qs\to0$, we may take $N$ sufficiently large that
$\beta_0-nqs/2>0$. Together with~\eqref{end:eq:Hnorm}, this gives
\begin{equation}\label{end:eq:singlelower}
 \gamma_X(Y,Z)\ge\frac{\beta_0-nqs/2}{s}(u^2+v^2)
 \ge\frac{\beta_0-nqs/2}{s(n+2\lambda^2)}\|H(Y,Z)\|_2^2.
\end{equation}

For each such fixed $N$, the uniform
expansion~\eqref{end:eq:oneexp} yields
\begin{equation}\label{end:eq:mainpositive}
 \mu_X\ge\frac{\beta_0-nqs/2}{s(n+2\lambda^2)}>0.
\end{equation}

\paragraph{The correlated product direction.}\label{end:sec:product}

For $Y\in E$, let $T_0(Y)$ have block $Y$ in position $(2,3)$,
$T_1(Y)$ have $I_n\otimes Y^T$ in $(1,5)$, and $T_2(Y)$ have
$Y\otimes I_n$ in $(5,1)$, with all other blocks zero. Define
\begin{equation}\label{end:eq:UV}
 U(Y)= \lambda T_0(Y)+T_1(Y)=H(Y,0),\qquad
 V(Y)= \lambda T_0(Y)+T_2(Y)=H(0,Y).
\end{equation}
Tensor products of these block maps act factorwise.
For the unit witness $W$ in the proposition, set
\begin{equation}\label{end:eq:M}
 M= (U\otimes U)(W)+(V\otimes V)(W).
\end{equation}
Then
$M\in V_X\otimes V_X$ and $M\perp X\otimes X$. The choice
$U\otimes U+V\otimes V$ keeps both support--kernel tensor blocks and
omits the $T_1\otimes T_2$ and $T_2\otimes T_1$ terms.

Index a tensor block by $(i,j)$, using block $i$ from the first factor
and block $j$ from the second. The table lists every nonzero block of $M$.
\begin{center}
\renewcommand{\arraystretch}{1.18}
\begin{tabular}{lll}
\toprule
Row block & Column block & Nonzero block of $M$\\
\midrule
$(2,2)$&$(3,3)$&$2\lambda^2(T_0\otimes T_0)(W)$\\
$(1,2)$&$(5,3)$&$\lambda(T_1\otimes T_0)(W)$\\
$(2,1)$&$(3,5)$&$\lambda(T_0\otimes T_1)(W)$\\
$(5,2)$&$(1,3)$&$\lambda(T_2\otimes T_0)(W)$\\
$(2,5)$&$(3,1)$&$\lambda(T_0\otimes T_2)(W)$\\
$(1,1)$&$(5,5)$&$(T_1\otimes T_1)(W)$\\
$(5,5)$&$(1,1)$&$(T_2\otimes T_2)(W)$\\
\bottomrule
\end{tabular}
\end{center}
The maps $T_0$, $T_1/\sqrt n$, and $T_2/\sqrt n$ preserve $\|\cdot\|_2$, and the block positions above are disjoint. Therefore,
\begin{equation}\label{end:eq:Mnorm}
 \|M\|_2^2=4\lambda^4+4n\lambda^2+2n^2>0.
\end{equation}

Including the base-point diagonal, the table gives six disjoint components: one support triangular block, four one-sided exterior blocks, and a two-sided component joining tensor blocks $(1,1)$ and $(5,5)$. All other diagonal blocks are unchanged. Simultaneous row and column permutations give a direct sum, so their $\|\cdot\|_1$ values add. In the joint-kernel component, reshuffling gives
\begin{equation}\label{end:eq:reshuffle}
 I_{n^2}\otimes W^T,\qquad W\otimes I_{n^2}.
\end{equation}
The support row and column permutations coincide, preserving
the base block $s^2I_{n^4}$; kernel permutations may differ because
its base block is zero.

For a real perturbation parameter $\varepsilon$,
Lemma~\ref{end:lem:external} applies with
\[
 (m,n,s,Y,Z)\longmapsto(m^2,n^2,s^2,\varepsilon W,\varepsilon W).
\]
The support--kernel contribution depends on $\nu$, while the factor estimate depends on $L$.

\paragraph{The negative product coefficient.}
The triangular component has support value $a^2$ and perturbation $2\varepsilon \lambda^2W$, contributing $\lambda^4/a^2$. Each one-sided component has support value $sa$ and perturbation norm squared $n\lambda^2$, giving a total $2n\lambda^2/(sa)$. The joint-kernel contribution is $(n^2+\nu)/s^2$. Thus
\begin{equation}\label{end:eq:productunnormalized}
 \begin{split}
 \|X\otimes X+\varepsilon M\|_1
 =q^2+\varepsilon^2\left[
 \frac{\lambda^4}{a^2}+\frac{2n\lambda^2}{sa}+\frac{n^2+\nu}{s^2}
 \right]+O(\varepsilon^4).
 \end{split}
\end{equation}
For fixed $M$ and real $\varepsilon\to0$, division by $\sqrt{1+\varepsilon^2\|M\|_2^2}$ and~\eqref{end:eq:Mnorm} give
\begin{align}
 \frac{\|X\otimes X+\varepsilon M\|_1}{\sqrt{1+\varepsilon^2\|M\|_2^2}}
 &=q^2+g\varepsilon^2+O(\varepsilon^4),\label{end:eq:productexp}\\
 g= {}&\lambda^4(a^{-2}-2q^2)
 +2n\lambda^2\bigl((sa)^{-1}-q^2\bigr)+n^2(s^{-2}-q^2)+s^{-2}\nu.
 \label{end:eq:g}
\end{align}
Substituting~\eqref{end:eq:tp} into~\eqref{end:eq:g} and multiplying by
$s^2$ gives
\begin{equation}\label{end:eq:scaledg}
\begin{split}
 s^2g={}&\nu+n^2-\frac{(n+c)^2}{2}
 +\frac{(n+c)^2}{4q^2a^2}+\frac{n(n+c)}{qa}-n(n+c)qs-n^2q^2s^2.
\end{split}
\end{equation}
As $N\to\infty$, we have $qa\to\infty$ and $qs\to0$.
Equation~\eqref{end:eq:scaledg} therefore yields
\begin{equation}\label{end:eq:negative}
 \lim_{N\to\infty}s^2g
 =\nu+n^2-\frac{(n+c)^2}{2}
 =\nu-c^2+\frac{(n-c)^2}{2}<0.
\end{equation}
Choose one finite $N$ large enough that $qa>1/2$,
$\beta_0-nqs/2>0$, and $g<0$.
All dimensions and spectral parameters are now fixed. The uniform
estimate~\eqref{end:eq:mainpositive} proves factor quadratic growth,
while~\eqref{end:eq:productexp} shows a decrease in the normalized objective for every sufficiently small nonzero real $\varepsilon$. In particular,
\begin{equation}\label{end:eq:productmu}
 \mu_{X\otimes X}\le\frac{g}{\|M\|_2^2}<0.
\end{equation}
The choice of $N$ precedes the limit $\varepsilon\to0$; no local
radius uniform in $N$ is needed.
\end{proof}

\subsubsection*{The auxiliary $\|\cdot\|_1$ estimates}

It remains to realize the norm gap in Proposition~\ref{end:prop:localization}.
The auxiliary space has uniformly large $\|\cdot\|_1$ on its unit sphere,
but its tensor square contains a unit vector with a smaller trace norm
than the product of the factor lower bounds.

\begin{lemma}[Finite-dimensional norm estimates]\label{end:lem:input}
Set $n= 448$ and $L= 7n/8$. There exist a finite integer $m\ge n$, a complex-linear subspace
$E\subset M_{m,n}(\C)$, and a matrix $W\in E\otimes E\subset M_{m^2,n^2}(\C)$ such that
\begin{align}
 \|Y\|_1^2&\ge L\|Y\|_2^2\qquad(Y\in E),\label{end:eq:inputone}\\
 \|W\|_2&=1,\qquad
 \nu=\|W\|_1^2\le\frac34n^2-n+1<\frac34n^2.\label{end:eq:inputtwo}
\end{align}
The two tensor factors are the same space $E$; no conjugate space is required in the second factor.
\end{lemma}

The choice $n=448$ gives $n^2/(n+64)=7n/8$ in the one-copy estimate.
These constants ensure the quantitative gap required by
Proposition~\ref{end:prop:localization}; the localization argument itself
does not require this particular value of $n$.
Appendix~\ref{app:input} proves the lemma using strong
approximation~\cite[Theorem 1.1]{MageeThomas2023}, a Haagerup
inequality~\cite[Proposition 3.2]{CollinsYoun2022}, and the norm and rank estimates of~\cite[Sections 4--6]{ZhenZhuChenWang2026}.

\begin{proof}[Proof of Theorem~\ref{end:thm:main}]
Use the auxiliary space and witness of Lemma~\ref{end:lem:input}. With
$L=7n/8$, their bounds give
\[
 \nu<\frac34n^2
 <\frac{97}{128}n^2
 =L^2-\frac{(n-L)^2}{2}.
\]
Proposition~\ref{end:prop:localization} therefore applies. The resulting matrix $X$ has a nontrivial kernel, and~\eqref{end:eq:productmu} gives a direction of decrease on the unit sphere at $X\otimes X$.
\end{proof}

\subsection{Sufficient endpoint stability and a contrasting example}
\subsubsection*{A sufficient regular-curvature criterion}
At $p=1$, local quadratic growth tensorizes if each factor has vanishing
support trace on $V_X$ and a positive definite regular form on $W_X$.

\begin{proposition}[A sufficient singular endpoint criterion]\label{ext:prop:endpoint}
Let $p= 1$ and $X_i\in S(K_i)$, where
$K_i\subset M_{m_i,n_i}(\C)$ for $i=1,2$.
For each factor, let $H_{11}$ denote the support block of $H$.
Suppose $\Tr H_{11}=0$ for every $H\in V_{X_i}$ and $b_{X_i}$ is
positive definite on $W_{X_i}$ under the regular convention
\eqref{ext:eq:zero}. Then both factors and their tensor product
have local quadratic growth.
\end{proposition}
\begin{proof}
The compactness argument proving sufficiency in Lemma~\ref{ext:lem:qg}
also applies at $p=1$ under the assumed trace identity. The linear
positive-cluster term vanishes in every tangent direction. If a limiting
unit direction has a nonzero null--null block, a small singular value of
order $\varepsilon$ dominates the bounded quadratic terms. Otherwise,
the regular positive-cluster curvature gives a strictly positive
quadratic contribution, and the small-cluster contribution is
nonnegative. Thus each factor has local quadratic growth.

Comparison~\eqref{ext:eq:entrywise} holds at $p=1$ by the direct
coefficient comparison above.
The proof of Theorem~\ref{ext:thm:singular} then gives
the product trace identity and positive definiteness of the product
regular curvature on $W_X$. The same compactness argument proves
product quadratic growth.
\end{proof}

\subsubsection*{Quadratic growth with negative regular curvature}
Positive regular curvature is not necessary for quadratic growth:
the term from small singular values in~\eqref{ext:eq:endpoint} can offset a negative value of $b_X$. The following $3\times3$ matrix example shows this.

Using the standard matrix units $E_{ij}\in M_3(\C)$, define
\begin{equation}\label{ext:eq:example}
 X= \diag\!\left(\frac15,\frac{2\sqrt6}{5},0\right),\qquad
 Y= \sqrt{\frac{21}{50}}(E_{12}+E_{21})+\frac{\sqrt2}{5}(E_{13}+E_{31}),
 \qquad K= \operatorname{span}\{X,Y\}.
\end{equation}
The matrices satisfy $\|X\|_2=\|Y\|_2=1$ and $\ip{X}{Y}=0$, so
$V_X=\C Y$. Put $q= f_1(X)=(1+2\sqrt6)/5$. Every tangent
direction has $H_{22}=0$ and $\Tr H_{11}=0$. For a unit direction
$e^{i\theta}Y$, $\theta\in\R$, direct substitution gives
\begin{equation}\label{ext:eq:excoeff}
 b_X(e^{i\theta}Y)=\frac45-q+\frac{21}{25q}(1-\cos2\theta),\qquad
 \norm{H_{21}S^{-1}H_{12}}_1=\frac25.
\end{equation}
By~\eqref{ext:eq:endpoint},
\[
 f_1\!\left(\frac{X+t e^{i\theta}Y}{\sqrt{1+t^2}}\right)-q
 =\frac{t^2}{2}\left[
 \frac85-q+\frac{21}{25q}(1-\cos2\theta)
 \right]+o(t^2).
\]
The minimum coefficient of $t^2$ over $\theta$ is
$(8/5-q)/2>0$, whereas the regular form at $Y$ is
$b_X(Y)=4/5-q<0$. The remainder is uniform on the compact phase
circle. Hence $X$ has local quadratic growth and fails the regular
positivity condition of Proposition~\ref{ext:prop:endpoint}.

\section{Discussion}\label{sec:discussion}
The threshold $\alpha=1/2$ reflects two different mechanisms. At invertible
points, a divided-difference coefficient changes sign at $p=2\alpha=1$;
for $1\le p<2$, strict mixed curvature and nonlinear control of flat
factor directions yield local additivity. At singular points, singular
values created at second order contribute beyond quadratic order for
$p>1$, but can offset negative regular curvature at $p=1$. The endpoint
construction shows that this compensation need not survive tensor products.

The sufficient endpoint criterion in Proposition~\ref{ext:prop:endpoint}
requires vanishing support trace in every tangent direction and positive
regular curvature on the subspace with zero null--null block. The
subsequent example shows that the latter condition is not necessary for
factor quadratic growth. A complete criterion for endpoint local
additivity would also need to account for the contribution of newly
created singular values under tensor products; smaller explicit
counterexamples would help clarify this mechanism.

For $1/2<\alpha<1$, the principal open question is whether singular local
minima without quadratic growth tensorize.

\clearpage
\addtocontents{toc}{\protect\setcounter{tocdepth}{1}}
\appendix
\renewcommand{\thesection}{\Alph{section}}
\renewcommand{\thesubsection}{\thesection.\arabic{subsection}}

\section{Construction of the auxiliary matrix space}\label{app:input}
The construction combines two properties of a product of free groups.
Spectral estimates give a lower bound for the one-copy trace norm,
while commutation between the two free factors creates repeated columns
in a tensor witness, yielding a rank bound and hence the required
upper bound on its trace norm.
A real orthogonal representation allows this witness to lie in
$E\otimes E$, with the same space in both tensor factors.

We prove Lemma~\ref{end:lem:input} in three steps: obtain a
finite-dimensional real orthogonal representation with a uniform bound
for the matrix sums below, deduce the one-copy $\|\cdot\|_1$ estimate,
and construct a witness $W\in E\otimes E$ with $\|W\|_2=1$ and
$\|W\|_1^2\le\frac34n^2-n+1$. The argument uses the representation
theorem in~\cite[Theorem 1.1]{MageeThomas2023} and the product Haagerup
inequality in~\cite[Proposition 3.2]{CollinsYoun2022};
the purity and tensor-rank estimates
follow~\cite[Sections 4--6]{ZhenZhuChenWang2026}.
Haagerup's inequality and strong convergence had already yielded global
nonadditivity through random unitary channels~\cite{Collins2018}.

\subsection{Group and representation estimates}
Let $\mathbb F_{112}$ denote the free group on $112$ generators, and set
\[
 G= \mathbb F_{112}\times\mathbb F_{112}.
\]
Let $\mathcal S_i$ consist of the standard generators and their inverses in the $i$th factor. Define
\[
 \mathcal S= \mathcal S_1\sqcup\mathcal S_2,
 \qquad |\mathcal S_1|=|\mathcal S_2|=224,
 \qquad n=|\mathcal S|=448.
\]
Let $\lambda_G$ be the left regular representation of $G$.
Representations are extended complex-linearly to $\C[G]$.

The group $G$ is the right-angled Artin group of the complete bipartite graph with $112$ vertices in each part. Thus~\cite[Theorem 1.1]{MageeThomas2023} supplies positive integers $d_k$ and unitary representations $\rho_k:G\to\mathrm U(d_k)$ such that
\begin{equation}\label{end:eq:strong}
 \|\rho_k(z)\|_\infty\longrightarrow\|\lambda_G(z)\|_\infty
 \qquad\text{for every }z\in\C[G].
\end{equation}

For nonnegative integers $\ell_1,\ell_2$, say that a group element has length $(\ell_1,\ell_2)$ if its reduced word in the $i$th free factor has length $\ell_i$. The product Haagerup inequality~\cite[Proposition 3.2]{CollinsYoun2022} gives, for every finitely supported coefficient function $f:G\to\C$ supported at this length, with $\|f\|_2= (\sum_{g\in G}|f(g)|^2)^{1/2}$,
\begin{equation}\label{end:eq:haagerup}
 \left\|\sum_{g\in G}f(g)\lambda_G(g)\right\|_\infty
 \le(\ell_1+1)(\ell_2+1)\|f\|_2.
\end{equation}
The cited statement is for $\mathbb F_\infty\times\mathbb F_\infty$. Embed each finitely generated factor using its first $112$ generators; word lengths are preserved, and restriction of the ambient regular representation to $G$ is a direct sum of copies of $\lambda_G$. Hence the same estimate holds on $G$.

\subsection{A uniform bound for the matrix sums}
Let
\[
 \mathcal A_n= \{X=X^*\in M_n(\C):\Tr X=0,\ \|X\|_2=1\}.
\]
Index the entries of $X=(x_{st})$ by $s,t\in\mathcal S$. For a unitary representation $\pi$, define
\begin{equation}\label{end:eq:radius}
 T_\pi(X)=\sum_{s,t\in\mathcal S}x_{st}\pi(s^{-1}t).
\end{equation}
Fix $X\in\mathcal A_n$. The diagonal terms in $T_{\lambda_G}(X)$ cancel because $\Tr X=0$. Define the nonnegative numbers
\[
 x_i^2=\sum_{\substack{s,t\in\mathcal S_i\\s\ne t}}|x_{st}|^2
 \quad(i=1,2),\qquad
 z^2=\sum_{\substack{s\in\mathcal S_1,\ t\in\mathcal S_2\\
                     \text{or }s\in\mathcal S_2,\ t\in\mathcal S_1}}|x_{st}|^2.
\]
They satisfy $x_1^2+x_2^2+z^2\le\|X\|_2^2=1$. Within a factor, every word $s^{-1}t$ with $s\ne t$ has reduced length two and a unique ordered-pair preimage. Equation~\eqref{end:eq:haagerup} therefore bounds these two contributions by $3x_1$ and $3x_2$.

A cross-factor word has exactly two ordered-pair preimages, $(s,t)$ and $(t^{-1},s^{-1})$. Combining their coefficients costs at most $\sqrt2$ in $\ell^2$. Its length is $(1,1)$, so the cross-factor contribution is at most $4\sqrt2\,z$. The triangle and Cauchy--Schwarz inequalities give
\begin{equation}\label{end:eq:regularbound}
 \|T_{\lambda_G}(X)\|_\infty
 \le3x_1+3x_2+4\sqrt2\,z
 \le\sqrt{50}<8.
\end{equation}

We next transfer this bound to a real orthogonal representation. Realify $\rho_k$ by setting
\[
 \pi_k(g)= 
 \begin{pmatrix}
 \operatorname{Re}\rho_k(g)&-\operatorname{Im}\rho_k(g)\\
 \operatorname{Im}\rho_k(g)&\operatorname{Re}\rho_k(g)
 \end{pmatrix}\in O(2d_k).
\]
For $z=\sum_gc_gg\in\C[G]$, define $\bar z= \sum_g\overline{c_g}g$. The complex-linear extension of $\pi_k$ is unitarily equivalent to
\[
 \rho_k(z)\oplus\overline{\rho_k(\bar z)}.
\]
The matrices of $\lambda_G(g)$ in the standard basis are real, so complex conjugation gives $\|\lambda_G(\bar z)\|_\infty=\|\lambda_G(z)\|_\infty$. Applying~\eqref{end:eq:strong} to $z$ and $\bar z$ shows that $\pi_k$ also converges strongly to $\lambda_G$.

The functions $X\mapsto\|T_\pi(X)\|_\infty$ are uniformly
$n$-Lipschitz on the compact set $\mathcal A_n$.
A finite net in $\mathcal A_n$ therefore upgrades the pointwise norm
convergence just proved to uniform convergence on this set.
Together with~\eqref{end:eq:regularbound}, this gives
$\|T_{\pi_k}(X)\|_\infty<8$ uniformly over $X\in\mathcal A_n$, for some $k$.
A finite direct sum increases its dimension without changing this bound.
We may therefore fix
\begin{equation}\label{end:eq:finitepi}
 \pi:G\longrightarrow O(m),\qquad m\ge n,
 \qquad\|T_\pi(X)\|_\infty\le8\quad(X\in\mathcal A_n).
\end{equation}

\subsection{A one-copy $\|\cdot\|_1$ estimate}
For $s\in\mathcal S$, write $O_s= \pi(s)$. Define
\begin{equation}\label{end:eq:J}
 J:\C^m\longrightarrow M_{m,n}(\C),\qquad
 J(u)= \frac1{\sqrt n}[O_su]_{s\in\mathcal S},
 \qquad E= J(\C^m).
\end{equation}
The map $J$ preserves $\|\cdot\|_2$.

Fix $u\in\C^m$ with $\|u\|_2=1$ and let $\Sigma= J(u)^*J(u)$. Then $\Sigma$ is positive semidefinite and $\Tr\Sigma=1$. For $X\in\mathcal A_n$, expanding the trace gives
\[
 \Tr(X\Sigma)=\frac1n u^*
 \left(\sum_{s,t}(X^T)_{st}O_s^*O_t\right)u
 =\frac1n u^*T_\pi(X^T)u.
\]
Since $X^T\in\mathcal A_n$, taking the supremum over $X\in\mathcal A_n$
and using~\eqref{end:eq:finitepi} give
\begin{equation}\label{end:eq:purity}
 \|\Sigma-I_n/n\|_2\le\frac8n,
 \qquad
 \Tr\Sigma^2=\frac1n+\|\Sigma-I_n/n\|_2^2
 \le\frac1n+\frac{64}{n^2}.
\end{equation}

Let $\lambda_j$ be the eigenvalues of $\Sigma$. H\"older's inequality gives
\[
 1=\sum_j\lambda_j
 \le\left(\sum_j\sqrt{\lambda_j}\right)^{2/3}
     \left(\sum_j\lambda_j^2\right)^{1/3}.
\]
Since $\sum_j\sqrt{\lambda_j}=\|J(u)\|_1$,
equation~\eqref{end:eq:purity} then gives
\[
 \|J(u)\|_1^2\ge\frac1{\Tr\Sigma^2}
 \ge\frac{n^2}{n+64}=\frac78n.
\]
Homogeneity proves~\eqref{end:eq:inputone} for every $Y\in E$.

\subsection{A witness in the tensor square}
Let $e_1,\ldots,e_m$ be the standard orthonormal basis of $\C^m$, and define
\begin{equation}\label{end:eq:W}
 W= \frac1{\sqrt m}\sum_{j=1}^mJ(e_j)\otimes J(e_j)\in E\otimes E.
\end{equation}
The matrices $J(e_j)$ are orthonormal, so $\|W\|_2=1$.
For row $(a,b)$ and column $(s,t)\in\mathcal S^2$, the matrix entry is
\[
 W_{(a,b),(s,t)}=\frac1{n\sqrt m}\sum_{j=1}^m(O_s)_{aj}(O_t)_{bj}
 =\frac{[\pi(st^{-1})]_{ab}}{n\sqrt m}.
\]

Here real orthogonality gives $O_t^T=O_t^{-1}$, which allows the same
space $E$ in both tensor factors.
Each column depends only on $st^{-1}$, so there are at most
$|\mathcal S\mathcal S^{-1}|$ distinct columns. This set contains one identity, $2(n/2)(n/2-1)$ same-factor nonidentity words, and $(n/2)^2$ cross-factor words. The cross-factor count uses commutation of the two factors. Hence
\[
 \rank W\le|\mathcal S\mathcal S^{-1}|
 =1+2\frac n2\left(\frac n2-1\right)+\frac{n^2}{4}
 =\frac34n^2-n+1.
\]
Define $\nu= \|W\|_1^2$. Cauchy--Schwarz applied to the nonzero singular values of $W$ gives
\[
 \nu\le\rank(W)\|W\|_2^2
 \le\frac34n^2-n+1.
\]
Together with the one-copy estimate, this proves Lemma~\ref{end:lem:input}. 

\section{Exact block-norm identities}\label{end:sec:identities}
We establish the $\|\cdot\|_1$ identities used to compute the endpoint factor and product coefficients. All support parameters and matrix dimensions are fixed in the expansions below.

\begin{lemma}[Two-sided exterior block]\label{end:lem:external}
Let $m\ge n$, $s>0$, and $Y,Z\in M_{m,n}(\C)$. Define
\[
 Y_{\mathrm{ext}}= I_n\otimes Y^T\in M_{n^2,mn}(\C),\qquad
 Z_{\mathrm{ext}}= Z\otimes I_n\in M_{mn,n^2}(\C).
\]
Then
\begin{equation}\label{end:eq:externalexact}
 \left\|\begin{pmatrix}sI_{n^2}&Y_{\mathrm{ext}}\\Z_{\mathrm{ext}}&0_{mn}\end{pmatrix}\right\|_1
 =\sum_{i,j=1}^n\sqrt{s^2+\bigl(\sigma_i(Z)+\sigma_j(Y)\bigr)^2}.
\end{equation}
Consequently, uniformly as $(Y,Z)\to(0,0)$,
\begin{align}
 \left\|\begin{pmatrix}sI&Y_{\mathrm{ext}}\\Z_{\mathrm{ext}}&0\end{pmatrix}\right\|_1
 ={}&n^2s+\frac n{2s}\bigl(\|Y\|_2^2+\|Z\|_2^2\bigr)+\frac1s\|Y\|_1\|Z\|_1
 +O\bigl((\|Y\|_2+\|Z\|_2)^4\bigr).
 \label{end:eq:externalexp}
\end{align}
\end{lemma}

\begin{proof}
Choose full singular-value decompositions
$Y=U_Y\Sigma_YR_Y^*$ and $Z=U_Z\Sigma_ZR_Z^*$. Use $R_Z\otimes\overline{R_Y}$ for both support coordinate changes, $U_Z\otimes\overline{R_Y}$ for the zero-space rows, and $R_Z\otimes\overline{U_Y}$ for the zero-space columns. These unitary changes preserve $\|\cdot\|_1$ and transform the exterior blocks into
\[
 I_n\otimes\Sigma_Y^T,\qquad\Sigma_Z\otimes I_n.
\]
Permuting rows and columns now gives $n^2$ independent blocks
\[
 T_{ij}= \begin{pmatrix}s&\sigma_j(Y)\\\sigma_i(Z)&0\end{pmatrix}
 \qquad(1\le i,j\le n)
\]
and zero blocks. For a $2\times2$ matrix $T$, its two singular values
give $\|T\|_1^2=\|T\|_2^2+2|\det T|$. Applying this identity to each
$T_{ij}$ yields
$\|T_{ij}\|_1=\sqrt{s^2+(\sigma_i(Z)+\sigma_j(Y))^2}$,
proving~\eqref{end:eq:externalexact}.
Taylor expansion gives~\eqref{end:eq:externalexp}.
\end{proof}

\begin{lemma}[Triangular and one-sided blocks]\label{end:lem:otherblocks}
Let $a>0$ and $m\ge n$. For $T\in M_{m,n}(\C)$,
\begin{align}
 \left\|\begin{pmatrix}aI_m&T\\0&aI_n\end{pmatrix}\right\|_1
 &=(m-n)a+\sum_{j=1}^n\sqrt{4a^2+\sigma_j(T)^2}\notag\\
 &=(m+n)a+\frac{\|T\|_2^2}{4a}+O(\|T\|_2^4).
 \label{end:eq:triangular}
\end{align}
For positive integers $r,k$ and $T\in M_{r,k}(\C)$, a one-sided block satisfies
\begin{equation}\label{end:eq:onesided}
 \left\|\begin{pmatrix}aI_r&T\\0&0\end{pmatrix}\right\|_1
 =\Tr\sqrt{a^2I_r+TT^*}
 =ra+\frac{\|T\|_2^2}{2a}+O(\|T\|_2^4).
\end{equation}
The transposed placement has the same expansion, with the corresponding support dimension.
\end{lemma}

\begin{proof}
Singular-value coordinates reduce the triangular matrix to scalar
blocks $[a]$ and blocks
$\left(\begin{smallmatrix}a&\sigma_j(T)\\0&a\end{smallmatrix}\right)$,
giving~\eqref{end:eq:triangular}.
The one-sided trace formula follows from its Gram matrix;
Taylor expansion gives~\eqref{end:eq:onesided}.
\end{proof}

For fixed positive support parameters and matrix dimensions, the
remainders in~\eqref{end:eq:externalexp}, \eqref{end:eq:triangular},
and~\eqref{end:eq:onesided} are uniform over perturbation directions,
by Taylor's theorem.

\bibliographystyle{unsrtnat}
\bibliography{references}
\end{document}